\documentclass[letterpaper, 11pt]{article}

\usepackage{amsmath, amssymb, amsfonts, amsthm}
\usepackage{bm}
\usepackage{mathtools}
\usepackage{mathrsfs}
\usepackage{geometry}
\usepackage{setspace}
\usepackage[utf8x]{inputenc}
\usepackage[T1]{fontenc}
\usepackage{lmodern}
\usepackage{graphicx}
\usepackage{enumerate}
\usepackage[natural, dvipsnames, pdftex]{xcolor}
\usepackage{tikz}
\usepackage{verbatim}
\usepackage{hyperref}
\usepackage{cancel}
\usepackage[all]{xy}
\usepackage{mdframed}
\usepackage[capitalize]{cleveref}
\usepackage{todonotes}
\usepackage{comment}
\usepackage{booktabs}
\usepackage{tabularx}
\usepackage{array}
\usepackage{float}

\usepackage{colortbl}

\definecolor{pqhead}{RGB}{232,239,246}
\definecolor{pqrule}{RGB}{157,174,190}

\usepackage[numbers]{natbib}

\usepackage{enumitem}

\usepackage{indentfirst}
\theoremstyle{plain}
\newtheorem{thm}{Theorem}[section]
\newtheorem{lemma}[thm]{Lemma}
\newtheorem{prop}[thm]{Proposition}
\newtheorem{cor}[thm]{Corollary}

\theoremstyle{definition}
\newtheorem{defn}[thm]{Definition}

\theoremstyle{remark}

\newcommand{\F}{\mathbb{F}}

\newcommand{\spa}{\mathrm{span}}

\newcommand{\rank}{\mathrm{rank}}

\begin{document}

\title{Random Gabidulin Codes Achieve List Decoding Capacity over Arbitrary Base Fields}

\author{
Chen Yuan$^{*}$ \qquad Ruiqi Zhu$^{*}$\\[0.8em]
\normalsize $^{*}$Shanghai Jiao Tong University, Shanghai, China\\[0.3em]
\normalsize \texttt{\{chen\_yuan,sjtuzrq7777\}@sjtu.edu.cn}
}
\date{}
\maketitle

\begin{abstract}
Gabidulin codes are an important class of maximum rank distance (MRD) codes and can be viewed as the rank metric counterpart of Reed-Solomon codes. Guo, Xing, Yuan and Zhang (FOCS 2024 and RANDOM 2025) recently showed that random Gabidulin codes achieve list decoding capacity in the rank metric. However, the corrected versions of both results require $q\ge n-k-1$, where $q$ is the size of the base field and $n$ and $k$ are the length and dimension of the code.

In this paper, we remove this restriction and prove that random Gabidulin codes achieve list decoding capacity over any fixed base field $\F_q$. More precisely, for any prime power $q\ge2$, any rate $R\in(0,1)$ and any $0<\varepsilon<1-R$, for sufficiently large $n$, we can choose $m=O(n/\varepsilon^2)$ such that a random Gabidulin code of length $n$ and rate $R$ over $\F_{q^m}$ is $(1-R-\varepsilon,O(1/\varepsilon))$ average radius list decodable in the rank metric with high probability. Our proof builds on and improves the methods of these two works.
\end{abstract}

\section{Introduction}\label{sec:introduction}

Rank metric codes were introduced by Delsarte~\cite{Del78}. They have found applications in network coding~\cite{KK07,SKK08,KK08,SK09} and space time coding~\cite{LGB03,LK05}. They have also been used in the design and analysis of public key cryptosystems~\cite{Gib96,Gib95,Loi10,Loi17}. In theoretical computer science, rank metric codes have connections with low rank matrix recovery~\cite{FS12} and several topics in pseudorandomness, including rank condensers~\cite{FG15}, subspace designs~\cite{GWX16}, dimension expanders~\cite{GRX21}, and extractors~\cite{GVJZ23}.

A rank metric code is a collection of matrices in $\F_q^{m\times n}$ with $m\ge n$, where the distance between two matrices $A$ and $B$ is defined to be $\rank(A-B)$. By fixing a basis of $\F_{q^m}$ over $\F_q$, we may view such a code as a subset of $\F_{q^m}^n$. For two vectors $\mathbf{v},\mathbf{v}'\in\F_{q^m}^n$, their rank distance is $d_R(\mathbf{v},\mathbf{v}')=\rank_{\F_q}(\mathbf{v}-\mathbf{v}'),$ where the rank of a vector is the dimension of the $\F_q$-span of its coordinates. An $[n,k]_{\F_{q^m}}$ linear code has rate $R=k/n$ and, by the Singleton bound, minimum rank distance at most $n-k+1$. Codes attaining this bound are called maximum rank distance (MRD) codes.

Gabidulin codes~\cite{Del78,Gab85,Rot91} are an important class of MRD codes and can be viewed as the counterparts of Reed-Solomon codes in the rank metric. Let $\mathbf{\boldsymbol{\alpha}}=(\alpha_1,\ldots,\alpha_n)\in\F_{q^m}^n$ have coordinates linearly independent over $\F_q$. The corresponding Gabidulin code of dimension $k$ is
\[
    \mathcal{G}_{n,k}(\mathbf{\boldsymbol{\alpha}})=\left\{(f(\alpha_1),\ldots,f(\alpha_n)):
    f(X)=\sum_{s=0}^{k-1}x_s X^{q^s},\quad
    x_0,\ldots,x_{k-1}\in\F_{q^m}\right\}.
\]
Such a polynomial $f$ is called $q$-linearized. For $f\ne0$, its $q$-degree is the largest $s$ with $x_s\ne0$. The generator matrix $G_k(\mathbf{\boldsymbol{\alpha}})$ of $\mathcal{G}_{n,k}(\mathbf{\boldsymbol{\alpha}})$ has $(s+1,j)$th entry $\alpha_j^{q^s}$ for $0\le s<k$ and $1\le j\le n$. Gabidulin gave efficient encoding and unique decoding algorithms for these codes~\cite{Gab85}.

Ding~\cite{Din15} and Guruswami and Resch~\cite{GR18} studied the list decodability of random $\F_q$-linear rank metric codes. Guruswami and Xing~\cite{GX13} gave a Monte Carlo construction of efficiently list decodable Gabidulin subcodes. Guruswami and Wang~\cite{GW14} subsequently gave an explicit construction, also presented in the journal paper of Guruswami, Wang, and Xing~\cite{GWX16}. However, much less was known about the list decodability of Gabidulin codes themselves. For certain choices of evaluation points, Raviv and Wachter-Zeh~\cite{RWZ16,RWZ17} showed that some families of Gabidulin codes have exponentially large lists beyond the unique decoding radius. Here we study combinatorial list decoding, which asks for a bound on the list size rather than an efficient decoding algorithm.

A code $C\subseteq\F_{q^m}^n$ is $(\rho,L)$ list decodable in the rank metric if, for any $\mathbf{y}\in\F_{q^m}^n$, we have $|\{\mathbf{c}\in C:d_R(\mathbf{y},\mathbf{c})\le\rho n\}|\le L.$ For fixed list size $L$, the generalized Singleton bound of Shangguan and Tamo~\cite{ST20} gives the asymptotic upper bound $\frac{L}{L+1}(1-R)$ on the list decoding radius of a linear code of rate $R$ in the Hamming metric. As noted in~\cite[Lemma~1.2]{GXYZ24}, the same bound holds in the rank metric, since the rank distance between two vectors is at most their Hamming distance.

Guo, Xing, Yuan, and Zhang~\cite{GXYZ24} proved that random Gabidulin codes attain the generalized Singleton bound with high probability over sufficiently large extension fields. For fixed rate and list size, their sufficient bound on $m$ is quadratic in $n$. By allowing a gap from the generalized Singleton bound, the same authors~\cite{GXYZ25} reduced this bound to linear in $n$. For list size $L$ and $0<\eta<1-R$, \cite[Theorem~23]{GXYZ25} gives the radius $\frac{L}{L+1}(1-R-\eta)$ with a sufficient extension degree of order $L(L+1)n/\eta$. Thus the ratio $n/m$ can be bounded away from zero for fixed $L$ and $\eta$.

The July 2026 erratum appended to the full version of~\cite{GXYZ24} states that Theorem~1.3 and Corollary~1.4 of that paper require $q\ge n-k-1$. The erratum explicitly gives the same condition for Theorems~4 and~23 of~\cite{GXYZ25}. For a fixed rate $R\in(0,1)$, we have $n-k-1=(1-R)n-1=\Theta(n)$, so this assumption requires $q=\Omega(n)$. Thus these results do not cover fixed base fields at fixed rates. This leaves the following question: can random Gabidulin codes achieve list decoding capacity over a fixed base field while keeping $m$ linear in $n$?

We answer this question positively for every prime power $q\ge2$, including $q=2$. Random Gabidulin codes are list decodable up to radius $1-R-\varepsilon$ with list size $O(1/\varepsilon)$ and $m=O(n/\varepsilon^2)$ with high probability.

\subsection{Our Results}

As in~\cite{GXYZ24,GXYZ25}, we prove the stronger property of average radius list decodability. A code $C\subseteq\F_{q^m}^n$ is $(\rho,L)$ average radius list decodable if, for any $\mathbf{y}\in\F_{q^m}^n$ and any $L+1$ distinct codewords $\mathbf{c}_1,\ldots,\mathbf{c}_{L+1}\in C$, we have $\frac{1}{L+1}\sum_{i=1}^{L+1}d_R(\mathbf{y},\mathbf{c}_i)>\rho n.$ For a random Gabidulin code, we choose the evaluation tuple uniformly among vectors in $\F_{q^m}^n$ with coordinates linearly independent over $\F_q$.

\begin{samepage}
\begin{thm}\label{thm:intro-capacity}
Let $q\ge2$ be a prime power and let $1\le k<n$. Let $R=k/n$, $0<\varepsilon<1-R$, and $L=\lceil 2(1-R)/\varepsilon\rceil$. Suppose that $n\ge 4L\lceil\log_q(L+1)\rceil/\varepsilon$. Then there exists $m=O(n/\varepsilon^2)$ such that, with probability at least $1-2q^{-(L+1)n^2}$, a random Gabidulin code of rate $R$ and block length $n$ over $\F_{q^m}$ is $(1-R-\varepsilon,L)$ average radius list decodable in the rank metric. The implicit constant in the bound on $m$ is absolute.
\end{thm}
\end{samepage}

Average radius list decodability implies ordinary list decodability. For fixed $R$ and $\varepsilon$, the theorem gives $n/m=\Omega(\varepsilon^2)$ for all sufficiently large $n$, even for $q=2$. See Corollary~\ref{cor:capacity} for the proof.

More generally, for $L\ge2$ and $0<\eta<1-R$, under the condition $\eta n\ge 2L\lceil\log_q(L+1)\rceil$, Theorem~\ref{thm:random-gab} shows that a random Gabidulin code is $\bigl(\frac{L}{L+1}(1-R-\eta),L\bigr)$ average radius list decodable with high probability for $m=O((L+1)n/\eta)$. For the same $L$ and $\eta$, this improves the sufficient extension degree in \cite[Theorem~23]{GXYZ25} by a factor of $L$ and allows every prime power $q$. Taking $\eta=\varepsilon/2$ and $L=\lceil 2(1-R)/\varepsilon\rceil$ gives Theorem~\ref{thm:intro-capacity}.

\subsection{Technical Overview}
Our proof builds on~\cite{GXYZ24,GXYZ25}. Let $G_k$ be the generator matrix of an $[n,k]_K$ Gabidulin code, where $K$ is an extension field of $\F_q$. Suppose that $L+1$ distinct codewords $\mathbf{c}_i=\mathbf{x}_iG_k$ satisfy $\sum_{i=1}^{L+1}d_R(\mathbf{y},\mathbf{c}_i)\le L(n-k-\eta n)$ for some center $\mathbf{y}$. By translating the center and the codewords, we may assume that $\mathbf{x}_1=\mathbf{0}$. Let $V_i=\ker_{\F_q}(\mathbf{y}-\mathbf{c}_i)$ and let $\mathcal{V}_{[L+1]}=(V_1,\ldots,V_{L+1})$. Then $\sum_{i=1}^{L+1}\dim V_i\ge n+L(k+\eta n)$. The matrix $R_{G_k,\mathcal{V}_{[L+1]}}$ in~\cite{GXYZ25} represents the equations $(\mathbf{y}-\mathbf{x}_iG_k)A_i=\mathbf{0}$, where the columns of $A_i$ form a basis of $V_i$. Thus $(\mathbf{y},\mathbf{x}_2,\ldots,\mathbf{x}_{L+1})$ belongs to the kernel of $R_{G_k,\mathcal{V}_{[L+1]}}$. While~\cite{GXYZ25} aims for full column rank after restricting the center to the sum of the subspaces, it suffices to rule out kernel vectors with pairwise distinct messages (see Lemma~\ref{lem:bad-list}).

For $t\ge1$, put $D_t=(t-1)\lceil\log_q t\rceil$. We first prove that symbolic Gabidulin codes of length $N\ge k+D_{L+1}$ and dimension $k$ satisfy $\sum_{i=1}^{L+1}d_R(\mathbf{y},\mathbf{c}_i)>L(N-k-D_{L+1})$ for any center and any $L+1$ distinct codewords over any extension field $K$ of $\F_q(Z_1,\ldots,Z_N)$, where the evaluation points $Z_1,\ldots,Z_N$ are algebraically independent over $\F_q$. A key step is to study the coefficient matrix introduced in~\cite{GXYZ24}. Let $W_1,\ldots,W_b$ be subspaces of the $\F_q$-span of algebraically independent variables, and let $r_1,\ldots,r_b$ be positive integers with $\sum_{i=1}^b r_i=d$ and $\dim W_i=d-r_i$ for all $i\in[b]$. Write $p_{W_i}(X)=\prod_{w\in W_i}(X-w)$. The $i$th block of the $d\times d$ matrix $M$ consists of the coefficient vectors of $p_{W_i}(X),p_{W_i}(X)^q,\ldots,p_{W_i}(X)^{q^{r_i-1}}$. Under the dimension conditions in Lemma~\ref{lem:key-deficit}, the corrected version of \cite[Theorem~4.7]{GXYZ24} shows that $M$ has full rank when $q\ge b-1$. Since $b$ can be as large as $n-k$ in their proof of list decodability, this leads to the requirement $q\ge n-k-1$. Instead, for any prime power $q$, we prove that $\rank M\ge d-(b-1)\lceil\log_q b\rceil,$ where the rank is taken over the rational function field in these variables.

The difficulty for small $q$ lies in choosing a hyperplane. For $b\ge2$, assume $r_b=\max_{i\in[b]}r_i$. If $r_b\le\lceil\log_q b\rceil$, the last block alone gives the desired rank bound, since its rows correspond to polynomials of distinct $q$-degrees. Otherwise, we choose a hyperplane of this span containing $W_b$ but not containing $\bigcap_{i\in I}W_i$ for any nonempty tight subset $I$ of $[b-1]$. Here $I$ is tight if $\dim(\bigcap_{i\in I}W_i)=d-\sum_{i\in I}r_i$. Unlike the corrected proof of~\cite{GXYZ24}, we can choose the hyperplane without first treating tight proper subsets of size at least two separately. The union of intersecting tight sets is tight, so we only need to consider at most $b-1$ maximal tight sets. For each such set $I$, the image of $\bigcap_{i\in I}W_i$ in the quotient by $W_b$ has dimension at least $r_b$. A uniformly chosen $\F_q$-linear functional on this quotient thus vanishes on at least one of these images with probability at most $(b-1)q^{-r_b}<1$. This gives the required hyperplane without the assumption $q\ge b-1$. Intersecting each $W_i$ with this hyperplane allows us to decrease both $d$ and $r_b$ by one. Taking leading coefficients as in the corrected proof of~\cite{GXYZ24} then gives $\rank M\ge\rank M'+1$ for the new $(d-1)\times(d-1)$ coefficient matrix $M'$. See Lemma~\ref{lem:key-deficit}.

To use this rank bound, suppose that the symbolic distance inequality fails. As in~\cite{GXYZ25}, we select a minimal subfamily $\mathcal{V}_{[t]}=(V_1,\ldots,V_t)$ with $2\le t\le L+1$ and restrict the equations to their sum. Let $B$ be a matrix whose columns form an $\F_q$-basis of this sum. The new center is $\mathbf{y}B$ and the new evaluation vector is $\mathbf{\boldsymbol{\beta}}=(Z_1,\ldots,Z_N)B$, whose coordinates are algebraically independent over $\F_q$. Our main observation is to replace $G_k$ by $G_\kappa$, where $\kappa=k+D_t$. The subspace extension lemmas in~\cite{GXYZ24} give a coefficient matrix with at most $t$ blocks. Its rank is therefore at most $D_t$ below full rank, independent of the code length. Using the connection to the parity check matrix in~\cite{GXYZ25}, we obtain $\dim_K\ker R_{G_\kappa(\mathbf{\boldsymbol{\beta}}),\mathcal{V}_{[t]}}\le D_t$ (see Propositions~\ref{prop:key-images} and~\ref{prop:key-kernel}). The extra $D_t$ rows of $G_\kappa$ are crucial here. Raising the center and the message polynomials to the powers $q^j$, $0\le j\le D_t$, preserves the equations since the subspaces are over $\F_q$. The resulting polynomials have $q$-degree at most $k-1+D_t=\kappa-1$. After translating so that the first message is zero, the second message polynomial is nonzero, and its $D_t+1$ powers have distinct $q$-degrees. Thus the resulting vectors in the kernel are linearly independent, contradicting the dimension bound. See the proof of Lemma~\ref{lem:symbolic-list}.

For random assignment, we make two further changes to the proof of~\cite{GXYZ25}. Their symbolic rank bound is guaranteed after deleting up to $\lfloor\eta n/(t-1)\rfloor$ coordinates. By applying our symbolic list decoding result directly to the remaining coordinates, we can instead delete any $h=\lfloor\eta n-D_{L+1}\rfloor$ coordinates, provided that $\eta n\ge2D_{L+1}$. Fix a tuple $\mathcal{V}_{[L+1]}$ satisfying the dimension condition above. Since each subspace loses at most $h$ dimensions, any solution of the restricted equations has sum of distances at most $L(n-k-\eta n)\le L(n-h-k-D_{L+1})$. For every $J\subseteq[n]$ of size $n-h$, let $R_J$ be the reduced matrix at the symbolic evaluation points $(Z_j)_{j\in J}$, using the vectors of each $V_i$ supported on $J$, with coordinates outside $J$ deleted. Its kernel over $\F_q(Z_j:j\in J)$ contains no vector with pairwise distinct messages. As a vector space over an infinite field cannot be covered by finitely many proper subspaces, a fixed pair of messages (depending on $J$) is equal throughout the kernel. Adding the equations expressing this equality does not increase the rank. Choose a nonzero minor $P_J$ of largest order of $R_J$ (with $P_J=1$ if its rank is zero). Since assigning values to variables cannot increase rank, the two messages remain equal in every solution whenever $P_J$ remains nonzero after assignment. Restricting the center to $J$ preserves all messages, so a bad list corresponding to this tuple after assignment forces every $P_J$ to vanish (see Proposition~\ref{prop:collision}).

Instead of counting sequences of coordinates at which the rank drops, as in~\cite{GXYZ25}, we count common zeros. Our projection form of the Schwartz--Zippel lemma states that $|S|\le(\deg P)\max_{j\in[n]}|\pi_{-j}(S)|$ for a finite set $S\subseteq K^n$ on which a nonzero polynomial $P\in K[Z_1,\ldots,Z_n]$ vanishes (Lemma~\ref{lem:projection-sz}), where $\pi_{-j}$ deletes coordinate $j$. Let $\Gamma=L\sum_{s=0}^{k-1}q^s$ be the degree bound for the $P_J$. Choose $\alpha_1,\ldots,\alpha_n$ independently and uniformly from $\F_{q^m}$ and write $\mathbf{\boldsymbol{\alpha}}_J=(\alpha_j)_{j\in J}$. Since deleting a coordinate preserves the equations not involving that coordinate, induction on $h$ gives
\[
    \Pr\bigl[P_J(\mathbf{\boldsymbol{\alpha}}_J)=0
    \text{ for all }J\subseteq[n]\text{ with }|J|=n-h\bigr]
    \le\left(\frac{\Gamma}{q^m}\right)^{h+1}.
\]
See Lemma~\ref{lem:projection-power}. As $h+1>\eta n/2$, a union bound over at most $q^{(L+1)n^2}$ tuples, followed by conditioning on linear independence of the evaluation points, gives $m=O((L+1)n/\eta)$ with high probability. The improvement by a factor of $L$ in the sufficient extension degree comes from allowing about $\eta n$ rather than $\eta n/L$ deleted coordinates in the worst case of~\cite{GXYZ25}. See Theorem~\ref{thm:random-gab} and Corollary~\ref{cor:capacity}.

\paragraph{Organization.}
In Section~\ref{sec:preliminaries}, we introduce the notation, definitions, and known results used in this paper. In Section~\ref{sec:characterization}, we characterize the list decodability of Gabidulin codes using reduced matrices. In Section~\ref{sec:random-evaluations}, we prove our main results on random Gabidulin codes. Finally, in Section~\ref{sec:symbolic-proof}, we prove the key lemma on the list decodability of symbolic Gabidulin codes.

\section{Preliminaries}\label{sec:preliminaries}

We follow the notation and definitions in \cite[Section~2]{GXYZ25}. Vectors are row vectors unless stated otherwise. For a nonnegative integer $n$, write $[n]=\{1,\ldots,n\}$. Let $q$ be a prime power, let $\F_q$ be the field with $q$ elements, and let $K$ be a finite or infinite extension of $\F_q$. For a matrix $A\in K^{s\times u}$, we write $\rank_K A$ for its matrix rank over $K$ and $\ker_K A=\{\mathbf{v}\in K^u:A\mathbf{v}=\mathbf{0}\}$ for its right kernel, where $\mathbf{v}$ is a column vector. We omit the field subscript when it is clear from the context.

\subsection{Vector Spaces and Linear Codes}

For a set $S$ of vectors in a vector space over $K$, write $\spa_K S$ for its span over $K$. Let $\mathbf{e}_1,\ldots,\mathbf{e}_n$ be the standard basis of $\F_q^n$. Given a matrix $A$ over $\F_q$, we denote by $\langle A\rangle$ the subspace spanned by its columns over $\F_q$. For a subspace $V$ over $\F_q$, we write $\dim V$ for $\dim_{\F_q}V$. For finite dimensional $K$-vector spaces $U\subseteq V$, the codimension of $U$ in $V$ is $\dim_K V-\dim_K U$. A hyperplane is a subspace of codimension one. We identify subspaces of row vectors with the corresponding subspaces of column vectors by transposing their elements. Note that extending the field over which a matrix is considered does not change its rank.

For $J\subseteq[n]$, let $W_J=\spa_{\F_q}\{\mathbf{e}_j:j\in J\}$. For any row or column vector $\mathbf{v}$ of length $n$, let $\mathbf{v}_J$ be the subvector formed by the coordinates with indices in $J$, in increasing order. If $\mathbf{v}$ is a column vector, so is $\mathbf{v}_J$. The map $\mathbf{v}\mapsto\mathbf{v}_J$ is an isomorphism from $W_J$ onto $\F_q^{|J|}$. Thus $W_J$ has dimension $|J|$ and codimension $n-|J|$ in $\F_q^n$.

\begin{defn}[{\cite[Definition~6]{GXYZ25}}]\label{def:dual-space}
Let $V\subseteq\F_q^n$ be a linear subspace. Its orthogonal complement in $\F_q^n$ is
\[
    V^\perp=\{\mathbf{v}=(v_j)_{j=1}^n\in\F_q^n:
    \sum_{j=1}^n v_jx_j=0
    \text{ for every }\mathbf{x}=(x_j)_{j=1}^n\in V\}.
\]
\end{defn}
We have $\dim V^\perp=n-\dim V$ and $(V^\perp)^\perp=V$. We will use the following lemma.

\begin{lemma}\label{lem:orthogonal-complements}
Let $t\ge1$ and let $V_1,\ldots,V_t$ be subspaces of $\F_q^n$. Then
\[
    \left(\sum_{i=1}^t V_i\right)^\perp
    =\bigcap_{i=1}^t V_i^\perp,
    \qquad
    \left(\bigcap_{i=1}^t V_i\right)^\perp
    =\sum_{i=1}^t V_i^\perp.
\]
\end{lemma}
The second identity is \cite[Lemma~3]{GXYZ25}. Applying it to $V_1^\perp,\ldots,V_t^\perp$ and taking orthogonal complements gives the first.

For integers $n\ge1$ and $0\le k\le n$, an $[n,k]_K$ linear code $C$ is a subspace of $K^n$ of dimension $k$ over $K$. Its rate is $R=k/n$. Its dual code is the $[n,n-k]_K$ code $C^\perp=\{\mathbf{v}\in K^n:\mathbf{v}\mathbf{c}^{\top}=0\text{ for every }\mathbf{c}\in C\}$.
A matrix $G\in K^{k\times n}$ is a generator matrix of $C$ if $C=\{\mathbf{x}G:\mathbf{x}\in K^k\}$. A matrix $H\in K^{(n-k)\times n}$ is a parity check matrix of $C$ if $C=\{\mathbf{c}\in K^n:H\mathbf{c}^{\top}=\mathbf{0}\}$. A generator matrix of $C$ is a parity check matrix of $C^\perp$, and a parity check matrix of $C$ is a generator matrix of $C^\perp$.

For a tuple $\mathcal{V}_{[t]}=(V_1,\ldots,V_t)$ of subspaces of $\F_q^n$ and a set $I\subseteq[t]$, write $\mathcal{V}_I=(V_i)_{i\in I}$, with the indices in increasing order. We use the same convention for other tuples of subspaces.

\begin{defn}[{\cite[Definition~7]{GXYZ25}}]\label{def:tuple-dimension}
For $I\subseteq[t]$, define the dimension of the tuple $\mathcal{V}_I$ by
\[
    \dim(\mathcal{V}_I):=\sum_{i\in I}\dim V_i
    -\dim\left(\sum_{i\in I}V_i\right).
\]
Here the sum of an empty family of subspaces is $\{0\}$.
\end{defn}
For a tuple with one member, $\dim(\mathcal{V}_{\{i\}})=0$, while $\dim V_i$ is the ordinary dimension of the subspace $V_i$. For two spaces, $\dim(\mathcal{V}_{\{i,j\}})=\dim(V_i\cap V_j)$ whenever $i\ne j$.

\subsection{Rank Metric Codes and List Decoding}

Let $m,n$ be positive integers. The rank distance between two matrices $A,B\in\F_q^{m\times n}$ is defined by $d_R(A,B)=\rank_{\F_q}(A-B)$. Throughout this paper, we consider $m\ge n$. By fixing a basis of $\F_{q^m}$ over $\F_q$, we can identify each column of $A$ with an element of $\F_{q^m}$ and view $A$ as a vector $\mathbf{v}=(v_1,\ldots,v_n)\in\F_{q^m}^n$. Then $\rank_{\F_q}(A) =\dim_{\F_q}\spa_{\F_q}\{v_1,\ldots,v_n\}.$ We now define the $\F_q$-rank and the kernel subspace of a vector over $K$.

\begin{defn}[{\cite[Definition~9]{GXYZ25}}]\label{def:rank}
For $\mathbf{v}=(v_1,\ldots,v_n)\in K^n$, define
\[
    \rank_{\F_q}(\mathbf{v})
    =\dim_{\F_q}\spa_{\F_q}\{v_1,\ldots,v_n\}.
\]
\end{defn}

\begin{defn}[{\cite[Definition~10]{GXYZ25}}]\label{def:kernel-subspace}
For $\mathbf{v}=(v_1,\ldots,v_n)\in K^n$, define
\[
    \ker_{\F_q}(\mathbf{v})
    =\{\mathbf{u}=(u_1,\ldots,u_n)^{\top}\in\F_q^n:
    \mathbf{v}\mathbf{u}=0\}.
\]
This is the kernel of the $\F_q$-linear map $\F_q^n\to K$ sending a column vector $\mathbf{u}$ to $\mathbf{v}\mathbf{u}$.
\end{defn}

The following lemma relates the $\F_q$-rank of a vector to the dimension of its kernel subspace.

\begin{lemma}[{\cite[Lemma~6]{GXYZ25}}]\label{lem:rank-nullity}
For every $\mathbf{v}\in K^n$,
\[
    \rank_{\F_q}(\mathbf{v})
    =n-\dim_{\F_q}\ker_{\F_q}(\mathbf{v}).
\]
\end{lemma}

For any $\mathbf{v},\mathbf{v}'\in K^n$, define the rank distance $d_R(\mathbf{v},\mathbf{v}')=\rank_{\F_q}(\mathbf{v}-\mathbf{v}')$.

\begin{defn}[{\cite[Definition~11]{GXYZ25}}]\label{def:rank-metric-code}
An $[n,k]_K$ rank metric code is an $[n,k]_K$ linear code $C\subseteq K^n$ equipped with the rank distance $d_R$. For $k\ge1$, its minimum distance is
\[
    d_{\min}(C)=\min_{\substack{\mathbf{v},\mathbf{v}'\in C\\\mathbf{v}\ne\mathbf{v}'}}
    d_R(\mathbf{v},\mathbf{v}')
    =\min_{\mathbf{0}\ne\mathbf{v}\in C}\rank_{\F_q}(\mathbf{v}).
\]
\end{defn}
When $K=\F_{q^m}$, the rate also equals $\log_q|C|/(mn)$.

\begin{thm}[Singleton bound {\cite[Theorem~12]{GXYZ25}}]\label{thm:singleton}
Let $1\le k\le n$ and let $C$ be an $[n,k]_K$ rank metric code. Then $d_{\min}(C)\le n-k+1$.
\end{thm}
A rank metric code attaining the Singleton bound is called a maximum rank distance (MRD) code.

We recall the following notions of list decodability in the rank metric \cite[Section~1.1]{GXYZ25}.

\begin{defn}[List decodability]\label{def:list-decoding}
Let $\rho\in[0,1]$ and let $L$ be a positive integer. A code $C\subseteq K^n$ is $(\rho,L)$ list decodable if, for every $\mathbf{y}\in K^n$, $\bigl|\{\mathbf{c}\in C:d_R(\mathbf{y},\mathbf{c})\le\rho n\}\bigr|\le L.$
\end{defn}

The stronger notion of average radius list decodability is defined as follows.

\begin{defn}[Average radius list decodability {\cite[Definition~2]{GXYZ25}}]\label{def:average-radius}
Let $\rho\in[0,1]$ and let $L$ be a positive integer. A code $C\subseteq K^n$ is $(\rho,L)$ average radius list decodable if for any $\mathbf{y}\in K^n$ and $L+1$ distinct codewords $\mathbf{c}_1,\ldots,\mathbf{c}_{L+1}\in C$, we have $\frac{1}{L+1}\sum_{i=1}^{L+1}d_R(\mathbf{y},\mathbf{c}_i)>\rho n$.
\end{defn}
Every $(\rho,L)$ average radius list decodable code is $(\rho,L)$ list decodable. Indeed, if $L+1$ codewords were contained in a ball of radius $\rho n$, their average distance to its center would be at most $\rho n$.

\subsection{Gabidulin Codes}

Gabidulin codes are defined by evaluating $q$-linearized polynomials. A polynomial of the form $f(X)=\sum_{i=0}^h a_iX^{q^i}\in K[X]$ is called a $q$-linearized polynomial. For $f\ne0$, its $q$-degree $\deg_q f$ is the largest $i$ such that $a_i\ne0$. We put $\deg_q0=-\infty$. Since $f$ is $q$-linearized, we have $f(a+b)=f(a)+f(b)$ and $f(ca)=cf(a)$ for $a,b$ in any extension field of $K$ and $c\in\F_q$.

Let $s\ge1$ and $u\ge0$ be integers. For $\mathbf{\boldsymbol{\gamma}}=(\gamma_1,\ldots,\gamma_u)\in K^u$, define the $s\times u$ Moore matrix
\[
    G_s(\mathbf{\boldsymbol{\gamma}})
    =\bigl(\gamma_j^{q^i}\bigr)_{0\le i<s,\,1\le j\le u}.
\]
The elements $\gamma_1,\ldots,\gamma_u$ need not be linearly independent over $\F_q$. When $u=0$, $G_s(\mathbf{\boldsymbol{\gamma}})$ has $s$ rows and no columns. For any matrix $B$ over $\F_q$ with $u$ rows, we have $G_s(\mathbf{\boldsymbol{\gamma}})B=G_s(\mathbf{\boldsymbol{\gamma}}B)$, since raising to a power of $q$ is $\F_q$-linear.

\begin{lemma}[{\cite[Lemma~1.3.3]{Gos97}}]\label{lem:moore}
Let $u\ge1$ and let $\mathbf{\boldsymbol{\gamma}}=(\gamma_1,\ldots,\gamma_u)\in K^u$. Then $\det(G_u(\mathbf{\boldsymbol{\gamma}}))\ne0$ if and only if $\gamma_1,\ldots,\gamma_u$ are linearly independent over $\F_q$.
\end{lemma}

The following corollary is a direct consequence of Lemma~\ref{lem:moore}.

\begin{cor}\label{cor:moore-rank}
Let $s\ge1$ and $u\ge0$ be integers, and let $\mathbf{\boldsymbol{\gamma}}\in K^u$. Then $\rank_K(G_s(\mathbf{\boldsymbol{\gamma}}))=\min\{s,\rank_{\F_q}(\mathbf{\boldsymbol{\gamma}})\}$.
\end{cor}

\begin{proof}
Let $r=\rank_{\F_q}(\mathbf{\boldsymbol{\gamma}})$. If $r=0$, both sides of the claimed equality are zero. Assume that $r>0$. Choose $r$ elements of $\gamma_1,\ldots,\gamma_u$ that form a basis of their span over $\F_q$. Every column of $G_s(\mathbf{\boldsymbol{\gamma}})$ is an $\F_q$-linear combination of the corresponding $r$ columns, so $\rank_K(G_s(\mathbf{\boldsymbol{\gamma}}))\le\min\{s,r\}$. Now choose $\min\{s,r\}$ of these $r$ columns and take their first $\min\{s,r\}$ rows. By Lemma~\ref{lem:moore}, the resulting square matrix is nonsingular. Thus $\rank_K(G_s(\mathbf{\boldsymbol{\gamma}}))\ge\min\{s,r\}$.
\end{proof}

\begin{defn}[Gabidulin code {\cite[Definition~13]{GXYZ25}}]\label{def:gabidulin}
Let $1\le k\le n$ and let $\gamma_1,\ldots,\gamma_n\in K$ be linearly independent over $\F_q$. The Gabidulin code with evaluation tuple $\mathbf{\boldsymbol{\gamma}}=(\gamma_1,\ldots,\gamma_n)$ is the $[n,k]_K$ rank metric code
\[
    \mathcal{G}_{n,k}(\mathbf{\boldsymbol{\gamma}})=\{(f(\gamma_1),\ldots,f(\gamma_n)):
    f\in K[X]\text{ is $q$-linearized},\ \deg_q f<k\}.
\]
\end{defn}
For a message vector $\mathbf{x}=(x_0,\ldots,x_{k-1})\in K^k$, let $f_{\mathbf{x}}(X)=\sum_{i=0}^{k-1}x_iX^{q^i}$. Then $\mathbf{x}G_k(\mathbf{\boldsymbol{\gamma}})=(f_{\mathbf{x}}(\gamma_1),\ldots,f_{\mathbf{x}}(\gamma_n))$.
By Corollary~\ref{cor:moore-rank}, $G_k(\mathbf{\boldsymbol{\gamma}})$ has rank $k$, so it is a generator matrix of $\mathcal{G}_{n,k}(\mathbf{\boldsymbol{\gamma}})$.

Gabidulin codes are MRD codes. To see this, let $\mathbf{c}=(f(\gamma_1),\ldots,f(\gamma_n))$ be a nonzero codeword. Since $f$ is $q$-linearized,
\[
    \ker_{\F_q}(\mathbf{c})
    =\left\{\mathbf{u}=(u_1,\ldots,u_n)^{\top}\in\F_q^n:
    f\left(\sum_{i=1}^n u_i\gamma_i\right)=0\right\}.
\]
The evaluation points are linearly independent over $\F_q$, and $f$ has at most $q^{k-1}$ roots. Hence $\dim\ker_{\F_q}(\mathbf{c})\le k-1$. Lemma~\ref{lem:rank-nullity} gives $\rank_{\F_q}(\mathbf{c})\ge n-k+1$, and Theorem~\ref{thm:singleton} gives $d_{\min}(\mathcal{G}_{n,k}(\mathbf{\boldsymbol{\gamma}}))=n-k+1$.

For Gabidulin codes over finite fields, we take $K=\F_{q^m}$ with $m\ge n$. A random Gabidulin code is obtained by choosing the evaluation tuple uniformly from all vectors in $\F_{q^m}^n$ whose coordinates are linearly independent over $\F_q$.

The dual code of a Gabidulin code over a finite field is also a Gabidulin code.

\begin{lemma}[{\cite[Theorem~7.1]{GXYZ24}}]
\label{lem:gab-duality}
Let $K/\F_q$ be a finite field extension and let $1\le r<N$. Let $\mathbf{\boldsymbol{\zeta}}=(\zeta_1,\ldots,\zeta_N)\in K^N$, where $\zeta_1,\ldots,\zeta_N$ are linearly independent over $\F_q$. Put $s=N-r$. Then there exists a nonzero vector $\mathbf{\boldsymbol{\xi}}=(\xi_1,\ldots,\xi_N)\in K^N$ such that $G_r(\mathbf{\boldsymbol{\zeta}}) G_s(\mathbf{\boldsymbol{\xi}})^\top=0$. The choice of $\mathbf{\boldsymbol{\xi}}$ is unique up to a nonzero scalar in $K$. Moreover, $\xi_1,\ldots,\xi_N$ are linearly independent over $\F_q$, and $G_s(\mathbf{\boldsymbol{\xi}})$ is a parity check matrix of the code generated by $G_r(\mathbf{\boldsymbol{\zeta}})$.
\end{lemma}

\begin{defn}[Symbolic Gabidulin code {\cite[Definition~15]{GXYZ25}}]\label{def:symbolic-gabidulin}
Let $1\le k\le n$, let $Z_1,\ldots,Z_n$ be algebraically independent over $\F_q$, and write $\mathbf{Z}=(Z_1,\ldots,Z_n)$. For $J\subseteq[n]$, put $F_J=\F_q(Z_j:j\in J)$. The symbolic Gabidulin code $\mathcal{G}_{n,k}(\mathbf{Z})$ is the $[n,k]_{F_{[n]}}$ code with generator matrix $G_k(\mathbf{Z})$.
\end{defn}
We also use $G_k(\mathbf{Z})$ as a generator matrix over any extension field $K$ of $F_{[n]}$. The resulting code is still an $[n,k]_K$ Gabidulin code, since $Z_1,\ldots,Z_n$ remain linearly independent over $\F_q$.

\subsection{Subspace Polynomials and Intersections}

We need the following lemma on polynomials that vanish on subspaces.

\begin{lemma}[{\cite[Lemma~2.4]{GXYZ24}}]
\label{lem:linearized-poly}
Let $K$ be an extension field of $\F_q$ and let $W\subseteq K$ be an $\F_q$-linear subspace of finite dimension. Then $p_W(X)=\prod_{w\in W}(X-w)\in K[X]$ is a $q$-linearized polynomial.
\end{lemma}

By definition, $p_W(X)$ is monic and has $q$-degree $\dim W$. The next corollary describes how this polynomial changes when we adjoin one element to $W$.

\begin{cor}\label{lem:subspace-poly}
Let $W$ be an $\F_q$-subspace of $K$ of finite dimension. For any $z\in K\setminus W$, we have $p_{W+\spa_{\F_q}\{z\}}(X) =p_W(X)^q-p_W(z)^{q-1}p_W(X)$.
\end{cor}

\begin{proof}
Since $z\notin W$, the sets $az+W$ for $a\in\F_q$ form a partition of $W+\spa_{\F_q}\{z\}$. Since $p_W(X)$ is $q$-linearized by Lemma~\ref{lem:linearized-poly}, we have
\begin{align*}
    p_{W+\spa_{\F_q}\{z\}}(X)
    &=\prod_{a\in\F_q}p_W(X-az)
    =\prod_{a\in\F_q}(p_W(X)-ap_W(z))\\
    &=p_W(X)^q-p_W(z)^{q-1}p_W(X),
\end{align*}
where the last equality follows from
$\prod_{a\in\F_q}(T-a)=T^q-T$.
\end{proof}

For $\F_q$-subspaces $U_1,\ldots,U_t$ of a common vector space and integers $r_1,\ldots,r_t$, write $U(I)=\bigcap_{i\in I}U_i$ and $r(I)=\sum_{i\in I}r_i$ for any nonempty set $I\subseteq[t]$. Throughout, a partition $P_1\sqcup\cdots\sqcup P_s=[t]$ has nonempty, pairwise disjoint parts. We need the following two lemmas from \cite{GXYZ24}.

\begin{lemma}[{\cite[Lemma~3.6]{GXYZ24}}]
\label{lem:partition-allocation}
Let $1\le d\le N$ and $t\ge 1$, and let $U_1,\ldots,U_t\subseteq\F_q^N$ be subspaces of dimension at most $d$. Suppose that for any partition $P_1\sqcup\cdots\sqcup P_s=[t]$, we have $\sum_{j=1}^s\dim U(P_j)\le (s-1)d$. Then there exist nonnegative integers $r_1,\ldots,r_t$ with $\sum_{i=1}^t r_i=d$ such that $\dim U(I)\le d-r(I)$ for any set $\emptyset\neq I\subseteq[t]$.
\end{lemma}

\begin{lemma}[{\cite[Theorem~3.4]{GXYZ24}}]
\label{lem:space-extension}
Let $1\le d\le N$ and $t\ge1$, and let $U_1,\ldots,U_t\subseteq\F_q^N$ be subspaces. Suppose that there exist nonnegative integers $r_1,\ldots,r_t$ with $\sum_{i=1}^t r_i=d$ such that $\dim U(I)\le d-r(I)$ for any set $\emptyset\neq I\subseteq[t]$. Then there are subspaces $\widehat U_1,\ldots,\widehat U_t$ of $\F_q^N$ with $U_i\subseteq\widehat U_i$ and $\dim\widehat U_i=d-r_i$ for each $i\in[t]$. For every nonempty $I\subseteq[t]$, these subspaces satisfy $\dim\left(\bigcap_{i\in I}\widehat U_i\right)\le d-r(I).$
\end{lemma}

For $H\in K^{d\times n}$ and a subspace $U\subseteq\F_q^n$, choose $B\in\F_q^{n\times\dim U}$ such that $\langle B\rangle=U$. Let $H_U\subseteq K^d$ be the column space of $HB$ over $K$. Equivalently, $H_U=\spa_K\{H\mathbf{u}:\mathbf{u}\in U\}$, where the elements of $U$ are viewed as column vectors. In particular, $H_U$ does not depend on the choice of $B$.

Let $t\ge2$ and let $\mathcal{U}_{[t]}=(U_1,\ldots,U_t)$ be a tuple of subspaces of $\F_q^n$. For each $i\in[t]$, let $B_i\in\F_q^{n\times\dim U_i}$ such that $\langle B_i\rangle=U_i$. As in \cite[Definition~18]{GXYZ25}, define
\[
    M_{H,\mathcal{U}_{[t]}}=
    \begin{pmatrix}
        HB_1&HB_2&0&\cdots&0\\
        HB_1&0&HB_3&\cdots&0\\
        \vdots&\vdots&\vdots&\ddots&\vdots\\
        HB_1&0&0&\cdots&HB_t
    \end{pmatrix}.
\]
For $2\le i\le t$, block row $i-1$ has $HB_1$ in column block $1$ and $HB_i$ in column block $i$, with zeros in the other blocks. Thus for $t=2$ the matrix is $(HB_1\;\;HB_2)$. The entries of $M_{H,\mathcal{U}_{[t]}}$ lie in $K$, and it has $(t-1)d$ rows and $\sum_{i=1}^t\dim U_i$ columns. Its rank and kernel dimension do not depend on the chosen bases of $U_i$, since changing these bases gives invertible column operations. The following lemma relates its rank to the dimension of the intersection of $H_{U_1},\ldots,H_{U_t}$.

\begin{lemma}[{\cite[Lemma~9]{GXYZ25}}]\label{lem:intersection-rank}
With the notation above, we have
\[
    \rank_K M_{H,\mathcal{U}_{[t]}}
    =\sum_{i=1}^t\dim_K H_{U_i}
    -\dim_K\left(\bigcap_{i=1}^t H_{U_i}\right).
\]
\end{lemma}

\section{Characterization of the List Decodable Property}\label{sec:characterization}

We consider Gabidulin codes of length $n$ and rate $R=k/n$ over $\F_{q^m}$. Fix a prime power $q$ and $0<\varepsilon<1-R$. For all sufficiently large $n$, we show that one can take $m=O(n/\varepsilon^2)$ and $L=O(1/\varepsilon)$ so that a random Gabidulin code is $(1-R-\varepsilon,L)$ average radius list decodable with high probability. In this section, we follow the characterization of Guo, Xing, Yuan and Zhang \cite[Section~3]{GXYZ25}.

Let $1\le k\le n$ be integers, and let $G\in K^{k\times n}$ be a generator matrix of an $[n,k]_K$ code $C$. For a Gabidulin code, we may take $G=G_k(\mathbf{\boldsymbol{\gamma}})$, where the coordinates of $\mathbf{\boldsymbol{\gamma}}\in K^n$ are linearly independent over $\F_q$. Suppose that $t\ge2$ is an integer, that $a\in[0,n]$ is real, and that the distinct codewords $\mathbf{x}_iG$, with $\mathbf{x}_i\in K^k$ for $i\in[t]$, satisfy $\sum_{i=1}^t\rank_{\F_q}(\mathbf{y}-\mathbf{x}_iG)\le (t-1)(n-a)$ for some $\mathbf{y}\in K^n$. Subtract $\mathbf{x}_1G$ from the center and $\mathbf{x}_1$ from every message. This preserves all differences $\mathbf{y}-\mathbf{x}_iG$, so we may assume $\mathbf{x}_1=\mathbf{0}$. The inequality then reads
\[
   \rank_{\F_q}(\mathbf{y})+\sum_{i=2}^t\rank_{\F_q}(\mathbf{y}-\mathbf{x}_iG)\le (t-1)(n-a).
\]
For each $i\in[t]$, let $V_i=\ker_{\F_q}(\mathbf{y}-\mathbf{x}_iG)$, let $d_i=\dim V_i$, and fix a matrix $A_i\in\F_q^{n\times d_i}$ whose columns form a basis of $V_i$. Then $d_i=n-\rank_{\F_q}(\mathbf{y}-\mathbf{x}_iG)$ and $(\mathbf{y}-\mathbf{x}_iG)A_i=\mathbf{0}$. Transposing these equations gives the following system as in \cite[Section~3]{GXYZ25}.
\begin{equation}\label{eq:constraint}
 R_{G,\mathcal{V}_{[t]}}
 \begin{pmatrix}\mathbf{y}^\top\\\mathbf{x}_2^\top\\\vdots\\\mathbf{x}_t^\top\end{pmatrix}
 =
 \begin{pmatrix}
 A_1^\top & 0                   & \cdots & 0\\
 A_2^\top & -A_2^\top G^\top & \cdots & 0\\
 \vdots   & \vdots              & \ddots & \vdots\\
 A_t^\top & 0                   & \cdots & -A_t^\top G^\top
 \end{pmatrix}
 \begin{pmatrix}\mathbf{y}^\top\\\mathbf{x}_2^\top\\\vdots\\\mathbf{x}_t^\top\end{pmatrix}
 =\mathbf{0}.
\end{equation}
The block matrix in \eqref{eq:constraint} defines $R_{G,\mathcal{V}_{[t]}}$ for every matrix $G\in K^{k\times n}$ and every tuple $\mathcal{V}_{[t]}=(V_1,\ldots,V_t)$ of subspaces of $\F_q^n$, with $A_i$ chosen as above. This definition also applies when $n<k$, including $n=0$. In block row $i$, the first block is $A_i^\top$. If $i\ge2$, block $i$ is $-A_i^\top G^\top$. All other blocks are zero. The entries lie in $K$, and the matrix has $\sum_{i=1}^t d_i$ rows and $n+(t-1)k$ columns. We keep the bases fixed whenever we vary $G$. A change of basis gives invertible row operations, so the kernel over $K$ is independent of these choices. When we write $(\mathbf{y},\mathbf{x}_2,\ldots,\mathbf{x}_t)\in\ker_K R_{G,\mathcal{V}_{[t]}}$, we mean that the column formed by stacking their transposes belongs to the kernel, as in \eqref{eq:constraint}.

\begin{lemma}\label{lem:bad-list}
Let $G\in K^{k\times n}$ have rank $k$ over $K$, and let $C$ be the code it generates. Let $t\ge2$ be an integer and let $a\in[0,n]$ be real. There exist a center vector $\mathbf{y}\in K^n$ and $t$ distinct codewords $\mathbf{c}_1,\ldots,\mathbf{c}_t\in C$ with $\sum_{i=1}^t d_R(\mathbf{y},\mathbf{c}_i)\le (t-1)(n-a)$ if and only if there is a tuple $\mathcal{V}_{[t]}=(V_1,\ldots,V_t)$ of subspaces of $\F_q^n$ for which $\sum_{i=1}^t\dim_{\F_q}V_i\ge n+(t-1)a$ and $\ker_K R_{G,\mathcal{V}_{[t]}}$ contains a tuple $(\mathbf{z},\mathbf{x}_2,\ldots,\mathbf{x}_t)$ with $\mathbf{z}\in K^n$ and $\mathbf{0},\mathbf{x}_2,\ldots,\mathbf{x}_t$ pairwise distinct.
\end{lemma}

\begin{proof}
Let $V_i=\ker_{\F_q}(\mathbf{y}-\mathbf{c}_i)$ for $i\in[t]$. Then $\sum_{i=1}^t\dim_{\F_q} V_i =tn-\sum_{i=1}^t d_R(\mathbf{y},\mathbf{c}_i) \ge n+(t-1)a.$ Write $\mathbf{c}_i=\mathbf{x}_iG$, and let $\mathbf{z}=\mathbf{y}-\mathbf{c}_1$ and $\mathbf{x}'_i=\mathbf{x}_i-\mathbf{x}_1$ for $i\in[t]$. By the definition of $R_{G,\mathcal{V}_{[t]}}$, we have $(\mathbf{z},\mathbf{x}'_2,\ldots,\mathbf{x}'_t)\in\ker_K R_{G,\mathcal{V}_{[t]}}$. Moreover, $\mathbf{x}'_1=\mathbf{0},\mathbf{x}'_2,\ldots,\mathbf{x}'_t$ are pairwise distinct.

Conversely, let $(\mathbf{z},\mathbf{x}_2,\ldots,\mathbf{x}_t)\in\ker_K R_{G,\mathcal{V}_{[t]}}$ such that $\mathbf{x}_1=\mathbf{0},\mathbf{x}_2,\ldots,\mathbf{x}_t$ are pairwise distinct. By the definition of $R_{G,\mathcal{V}_{[t]}}$, we have $V_i\subseteq\ker_{\F_q}(\mathbf{z}-\mathbf{x}_iG)$ for all $i\in[t]$. Thus, $\sum_{i=1}^t d_R(\mathbf{z},\mathbf{x}_iG) \le tn-\sum_{i=1}^t\dim_{\F_q} V_i \le (t-1)(n-a).$ Since $\rank_K G=k$, $\mathbf{x}_1G,\ldots,\mathbf{x}_tG$ are pairwise distinct codewords, and we may take $\mathbf{y}=\mathbf{z}$ as their center.
\end{proof}

For $0<\eta<1-R$, we will apply Lemma~\ref{lem:bad-list} to the random code with $t=L+1$ and $a=k+\eta n$, corresponding to radius $\frac{L}{L+1}(1-R-\eta)$. We keep the condition on distinct messages because if $\sum_{i=1}^t V_i\ne\F_q^n$, then there is a nonzero $\mathbf{y}$ such that $(\mathbf{y},\mathbf{0},\ldots,\mathbf{0})\in\ker_K R_{G,\mathcal{V}_{[t]}}$.

We use the choice of a minimal set from the proof of \cite[Lemma~10]{GXYZ25} to obtain the following bounds.

\begin{lemma}\label{lem:minimal-family}
Let $L\ge1$ be an integer, let $u>0$ be real, and let $V_1,\ldots,V_{L+1}\subseteq\F_q^n$ be subspaces. Suppose that $\dim(\mathcal{V}_{[L+1]})\ge Lu$. Then, after permuting the subspaces $V_1,\ldots,V_{L+1}$, there exists $t\in\{2,\ldots,L+1\}$ such that $\dim(\mathcal{V}_{[t]})\ge(t-1)u$ and $\dim(\mathcal{V}_I)\le(|I|-1)u$ for any set $\emptyset\ne I\subsetneq[t]$. Moreover, for any partition $P_1\sqcup\cdots\sqcup P_s=[t]$ into nonempty parts, we have
\[
    \sum_{j=1}^s\dim\left(\sum_{i\in P_j}V_i\right)
    \ge\dim\left(\sum_{i=1}^t V_i\right)+(s-1)u.
\]
In particular, $\dim V_i\ge u$ for all $i\in[t]$.
\end{lemma}

\begin{proof}
Since $\dim(\mathcal{V}_{[L+1]})\ge Lu$, there is a set $S\subseteq[L+1]$ with $|S|\ge2$ and $\dim(\mathcal{V}_S)\ge (|S|-1)u$. Choose $S$ minimal under inclusion among all such sets. By permuting the subspaces $V_1,\ldots,V_{L+1}$, we may assume that $S=[t]$. The first two inequalities follow from the minimality of $S$ and the fact that $\dim(\mathcal{V}_{\{i\}})=0$.

For $s=1$, the inequality for the partition holds with equality. For $s\ge2$, we have
\[
\begin{aligned}
    \sum_{j=1}^s\dim\left(\sum_{i\in P_j}V_i\right)
    &=\sum_{i=1}^t\dim V_i
    -\sum_{j=1}^s\dim(\mathcal{V}_{P_j})\\
    &\ge\dim\left(\sum_{i=1}^t V_i\right)
    +(t-1)u-(t-s)u\\
    &=\dim\left(\sum_{i=1}^t V_i\right)+(s-1)u.
\end{aligned}
\]
Taking the partition $\{i\}\sqcup([t]\setminus\{i\})$ gives $\dim V_i\ge u$ for all $i\in[t]$.
\end{proof}

Let $t\ge2$ and let $\mathcal{V}_{[t]}=(V_1,\ldots,V_t)$ be a tuple of subspaces of $\F_q^n$. Let $J\subseteq[n]$. For each $i\in[t]$, set $V_i^J=\{\mathbf{v}_J:\mathbf{v}\in V_i\cap W_J\}\subseteq\F_q^{|J|}$ and $\mathcal{V}_{[t]}^J=(V_1^J,\ldots,V_t^J).$ Thus we first keep the vectors in $V_i$ supported on $J$ and then delete their coordinates outside $J$. For any $G\in K^{k\times n}$, let $G_J$ consist of the columns of $G$ indexed by $J$, in increasing order. Fix a basis of each $V_i^J$. Define $R_{G_J,\mathcal{V}_{[t]}^J}$ by \eqref{eq:constraint} using these bases and $G_J$. 

For the coordinate subspace $W_J$, the reduced matrix $R^J_{G,\mathcal{V}_{[t]}}$ of~\cite[Definition~17]{GXYZ25} keeps all $n$ center coordinates. With the same bases extended by zeros outside $J$, deleting its $n-|J|$ zero columns for center coordinates outside $J$ gives our matrix. These center coordinates are free, so deleting their columns reduces the kernel dimension over $K$ by $n-|J|$. The unknowns of $R_{G_J,\mathcal{V}_{[t]}^J}$ are $\mathbf{y}_J\in K^{|J|}$ and $\mathbf{x}_2,\ldots,\mathbf{x}_t\in K^k$. For $G=G_k(\mathbf{\boldsymbol{\gamma}})$, we have $G_J=G_k(\mathbf{\boldsymbol{\gamma}}_J)$ for every $\mathbf{\boldsymbol{\gamma}}\in K^n$.

\begin{lemma}\label{lem:restriction}
Let $G\in K^{k\times n}$ be any matrix and let $J\subseteq[n]$. Then $\dim V_i^J\ge\dim V_i-(n-|J|)$ for each $i\in[t]$. Moreover, if $(\mathbf{y},\mathbf{x}_2,\ldots,\mathbf{x}_t)\in\ker_K R_{G,\mathcal{V}_{[t]}}$, then $(\mathbf{y}_J,\mathbf{x}_2,\ldots,\mathbf{x}_t)\in\ker_K R_{G_J,\mathcal{V}_{[t]}^J}$.
\end{lemma}

\begin{proof}
The projection of $V_i$ onto the coordinates outside $J$ has kernel $V_i\cap W_J$ and rank at most $n-|J|$. Deleting the coordinates outside $J$ gives an isomorphism from this kernel onto $V_i^J$, so $\dim V_i^J\ge\dim V_i-(n-|J|)$.

Now let $(\mathbf{y},\mathbf{x}_2,\ldots,\mathbf{x}_t)\in\ker_K R_{G,\mathcal{V}_{[t]}}$ and put $\mathbf{x}_1=\mathbf{0}$. For any column vector $\mathbf{v}\in V_i\cap W_J$, we have $(\mathbf{y}_J-\mathbf{x}_iG_J)\mathbf{v}_J =(\mathbf{y}-\mathbf{x}_iG)\mathbf{v}=0.$ As $\mathbf{v}_J$ ranges over $V_i^J$, these equations give every row of the reduced system.
\end{proof}

\section{Random Assignment to Achieve the Capacity}
\label{sec:random-evaluations}

Let $q$ be a prime power and let $L\ge2$ be an integer. For every integer $t\ge1$, set $D_t=(t-1)\lceil\log_q t\rceil$, so $D_1=0$. We first state the following lemma for symbolic Gabidulin codes. Its proof is given in Section~\ref{sec:symbolic-proof}. We will apply it to the evaluation points left after deleting coordinates.

\begin{lemma}\label{lem:symbolic-list}
Let $k,N$ be positive integers with $N\ge k+D_{L+1}$, let $Z_1,\ldots,Z_N$ be algebraically independent over $\F_q$, and let $K$ be any extension of $F_{[N]}=\F_q(Z_1,\ldots,Z_N)$. Write $\mathbf{Z}=(Z_1,\ldots,Z_N)$. For any $L+1$ distinct codewords $\mathbf{c}_i=\mathbf{x}_iG_k(\mathbf{Z})$ with $\mathbf{x}_i\in K^k$ and any $\mathbf{y}\in K^N$, we have $\sum_{i=1}^{L+1} d_R(\mathbf{y},\mathbf{c}_i)>L(N-k-D_{L+1}).$
\end{lemma}

Fix positive integers $n,k,m$ with $1\le k<n\le m$, and let
$0<\eta<1-k/n$ with $\eta n\ge D_{L+1}$. Write
$\mathbf{\boldsymbol{\alpha}}=(\alpha_1,\ldots,\alpha_n)\in\F_{q^m}^n$ and let
$\rho_0=\frac{L}{L+1}(1-k/n-\eta)$. If the coordinates of
$\mathbf{\boldsymbol{\alpha}}$ are linearly independent over $\F_q$ and
the Gabidulin code $\mathcal{G}_{n,k}(\mathbf{\boldsymbol{\alpha}})$
is not $(\rho_0,L)$ average radius list decodable,
there are $L+1$ distinct codewords whose distances to some center sum to at
most $(L+1)\rho_0n=L(n-k-\eta n)$. Applying Lemma~\ref{lem:bad-list} with
$t=L+1$ and $a=k+\eta n$, we obtain $\F_q$-linear subspaces
$V_1,\ldots,V_{L+1}\subseteq\F_q^n$ such that
\begin{equation}\label{eq:random-dimension}
   \sum_{i=1}^{L+1}\dim_{\F_q} V_i\ge n+L(k+\eta n)
\end{equation}
and $\ker_{\F_{q^m}} R_{G_k(\mathbf{\boldsymbol{\alpha}}),\mathcal{V}_{[L+1]}}$ contains a tuple
$(\mathbf{y},\mathbf{x}_2,\ldots,\mathbf{x}_{L+1})$ such that
$\mathbf{0},\mathbf{x}_2,\ldots,\mathbf{x}_{L+1}$ are pairwise distinct.
Fix $V_1,\ldots,V_{L+1}\subseteq\F_q^n$ satisfying
\eqref{eq:random-dimension}.

Put $h=\lfloor\eta n-D_{L+1}\rfloor$. Since $D_{L+1}\le\eta n<n-k$, we have $0\le h<n$ and $N:=n-h\ge n-\eta n+D_{L+1}>k+D_{L+1}.$ Let $Z_1,\ldots,Z_n$ be algebraically independent over $\F_q$. For each $J\subseteq[n]$ of size $N$, write $\mathbf{Z}_J=(Z_j)_{j\in J}$ and
$\mathbf{\boldsymbol{\alpha}}_J=(\alpha_j)_{j\in J}$ in increasing coordinate order,
and use the field $F_J=\F_q(Z_j:j\in J)$. For the shortened spaces $V_i^J\subseteq\F_q^N$ from Section~\ref{sec:characterization}, choose a basis of each $V_i^J$ over $\F_q$. With these bases, write the reduced matrix as $R_J=R_J(\mathbf{Z}_J):=R_{G_k(\mathbf{Z}_J),\mathcal{V}_{[L+1]}^J}.$ The unknowns are a center $\mathbf{u}\in F_J^N$ and the $L$ messages
$\mathbf{x}_2,\ldots,\mathbf{x}_{L+1}$. For an extension field $K$ of $\F_q$ and a tuple $\mathbf{\boldsymbol{\gamma}}=(\gamma_j)_{j\in J}\in K^N$, let $R_J(\mathbf{\boldsymbol{\gamma}})$ denote the matrix obtained by substituting $Z_j=\gamma_j$ for every $j\in J$, using the same bases.

It suffices to show that two messages are equal throughout the kernel of $R_J$. For any extension field $K$ of $\F_q$ and $1\le i<j\le L+1$, define
\[
    H_{ij}(K)=
    \{(\mathbf{u},\mathbf{x}_2,\ldots,\mathbf{x}_{L+1})
    \in K^{N+Lk}:\mathbf{x}_i=\mathbf{x}_j\},
\]
where $\mathbf{u}\in K^N$, $\mathbf{x}_1=\mathbf{0}\in K^k$, and $\mathbf{x}_2,\ldots,\mathbf{x}_{L+1}\in K^k$. We stack the transposes as in \eqref{eq:constraint}. Let $T_{ij}\in\F_q^{k\times(N+Lk)}$ be the coefficient matrix of the equations $\mathbf{x}_i-\mathbf{x}_j=\mathbf{0}$ in this order of variables. Then $H_{ij}(K)=\ker_K T_{ij}$. It has codimension $k$ over $K$, since varying $\mathbf{x}_j$ with the other blocks fixed gives every value of $\mathbf{x}_i-\mathbf{x}_j\in K^k$.

\begin{prop}\label{prop:collision}
Fix any tuple $\mathcal{V}_{[L+1]}$ satisfying \eqref{eq:random-dimension}. For each $J\subseteq[n]$ of size $N=n-h$, form $R_J$ using the chosen bases of the $V_i^J$. Then there exist indices $1\le i<j\le L+1$ and a nonzero minor $P_J\in\F_q[Z_a:a\in J]$ of $R_J$ such that, for any extension field $K$ of $\F_q$ and any $\mathbf{\boldsymbol{\gamma}}\in K^N$ satisfying $P_J(\mathbf{\boldsymbol{\gamma}})\ne 0$, we have $\ker_K R_J(\mathbf{\boldsymbol{\gamma}}) \subseteq H_{ij}(K).$
\end{prop}

\begin{proof}
Let $(\mathbf{u},\mathbf{x}_2,\ldots,\mathbf{x}_{L+1})\in\ker_{F_J}R_J$ and put $\mathbf{x}_1=\mathbf{0}$. By the definition of $R_J$, we have $V_i^J\subseteq\ker_{\F_q}(\mathbf{u}-\mathbf{x}_iG_k(\mathbf{Z}_J))$ for all $i\in[L+1]$. By Lemma~\ref{lem:restriction}, $\dim V_i^J\ge\dim V_i-h$. It follows that
\begin{align*}
    \sum_{i=1}^{L+1}
    d_R(\mathbf{u},\mathbf{x}_iG_k(\mathbf{Z}_J))&\le (L+1)N-\sum_{i=1}^{L+1}\dim_{\F_q}V_i^J\le (L+1)n-\sum_{i=1}^{L+1}\dim_{\F_q}V_i\\
    &\le L(n-k-\eta n)\le L(N-k-D_{L+1}),
\end{align*}
where the last two inequalities follow from $\sum_{i=1}^{L+1}\dim_{\F_q}V_i\ge n+L(k+\eta n)$ and $h+D_{L+1}\le\eta n$, respectively.

Write $J=\{j_1<\cdots<j_N\}$. The elements $Z_{j_1},\ldots,Z_{j_N}$ are linearly independent over $\F_q$, so Corollary~\ref{cor:moore-rank} gives $\rank_{F_J}G_k(\mathbf{Z}_J)=k$. Thus distinct messages give distinct codewords. These elements are also algebraically independent over $\F_q$ and generate $F_J$ as a field over $\F_q$. We may therefore apply Lemma~\ref{lem:symbolic-list} with $Z_{j_a}$ as its $a$th indeterminate for $a\in[N]$ and with coefficient field $F_J$. If all the messages were distinct, the lemma would give a sum of distances greater than $L(N-k-D_{L+1})$, contradicting the bound above. Thus every vector in $\ker_{F_J}R_J$ belongs to $H_{ij}(F_J)$ for some $1\le i<j\le L+1$.

We now show that there is a pair $i,j$ such that $\ker_{F_J}R_J\subseteq H_{ij}(F_J)$. Let $W=\ker_{F_J}R_J$. Suppose that $W$ is not contained in any $H_{ij}(F_J)$. For each pair $i<j$, we can choose a coordinate of $\mathbf{x}_i-\mathbf{x}_j$ that is a nonzero linear form on $W$. The product of these linear forms is a nonzero polynomial. Since $F_J$ is infinite, there exists a vector in $W$ at which this polynomial is nonzero. For this vector, $\mathbf{x}_1,\ldots,\mathbf{x}_{L+1}$ are pairwise distinct, a contradiction.

Fix such a pair $i,j$ and let $a_J=\rank_{F_J}R_J$. Let $P_J$ be a nonzero minor of $R_J$ of order $a_J$, where we take $P_J=1$ if $a_J=0$. Since $\ker_{F_J}R_J\subseteq H_{ij}(F_J)$, we have
\[
    \rank_{F_J}\begin{pmatrix}R_J\\T_{ij}\end{pmatrix}
    =\rank_{F_J}R_J=a_J.
\]

Let $K$ be an extension field of $\F_q$ and let $\mathbf{\boldsymbol{\gamma}}\in K^N$ satisfy $P_J(\mathbf{\boldsymbol{\gamma}})\ne0$. Both $R_J$ and $T_{ij}$ have polynomial entries. Assigning values to $Z_a$, $a\in J$, cannot increase the rank of the matrix above, since a minor that is nonzero after the assignment must also be nonzero before the assignment. Thus,
\[
    \rank_K
    \begin{pmatrix}
        R_J(\mathbf{\boldsymbol{\gamma}})\\
        T_{ij}
    \end{pmatrix}
    \le a_J.
\]
On the other hand, since $P_J(\mathbf{\boldsymbol{\gamma}})\ne0$, we have $\rank_K R_J(\mathbf{\boldsymbol{\gamma}})\ge a_J$. It follows that
\[
    \rank_K R_J(\mathbf{\boldsymbol{\gamma}}) = \rank_K
    \begin{pmatrix}
        R_J(\mathbf{\boldsymbol{\gamma}})\\
        T_{ij}
    \end{pmatrix}
    =a_J.
\]
Hence $\ker_K R_J(\mathbf{\boldsymbol{\gamma}})\subseteq H_{ij}(K)$. This completes the proof.
\end{proof}

For the fixed tuple $\mathcal{V}_{[L+1]}$ and each $J\subseteq[n]$ of size $n-h$, choose a pair $i,j$ and a minor $P_J$ as in Proposition~\ref{prop:collision}, using the bases fixed for that $J$. Choose $\alpha_1,\ldots,\alpha_n$ independently and uniformly at random from $\F_{q^m}$. Let $\mathcal{B}(\mathcal{V}_{[L+1]})$ be the event that $\ker_{\F_{q^m}} R_{G_k(\mathbf{\boldsymbol{\alpha}}),\mathcal{V}_{[L+1]}}$ contains a vector $(\mathbf{y},\mathbf{x}_2,\ldots,\mathbf{x}_{L+1})$ over $\F_{q^m}$ such that $\mathbf{0},\mathbf{x}_2,\ldots,\mathbf{x}_{L+1}$ are pairwise distinct.

Suppose that $\mathcal{B}(\mathcal{V}_{[L+1]})$ occurs, and choose such a vector. By Lemma~\ref{lem:restriction}, the vector $(\mathbf{y}_J,\mathbf{x}_2,\ldots,\mathbf{x}_{L+1})$ belongs to $\ker_{\F_{q^m}} R_J(\mathbf{\boldsymbol{\alpha}}_J)$ for every such $J$. Since $\mathbf{0},\mathbf{x}_2,\ldots,\mathbf{x}_{L+1}$ are pairwise distinct, Proposition~\ref{prop:collision} gives $P_J(\mathbf{\boldsymbol{\alpha}}_J)=0$ for every such $J$. Hence
\begin{equation}\label{eq:all-minors-vanish}
    \mathcal{B}(\mathcal{V}_{[L+1]})\subseteq\bigcap_{\substack{J\subseteq[n]\\|J|=n-h}}\{P_J(\mathbf{\boldsymbol{\alpha}}_J)=0\}.
\end{equation}

Here and below, $\deg$ of a multivariate polynomial denotes its total degree. We now bound $\deg P_J$. The $N$ columns of $R_J$ for the center have entries in $\F_q$. For $i=2,\ldots,L+1$ and $0\le s<k$, the entries in the column corresponding to the coefficient of $X^{q^s}$ in $f_{\mathbf{x}_i}(X)$ have degree at most $q^s$. Since each term in the determinant of a square submatrix contains at most one entry from each column of $R_J$, we have $\deg P_J\le\Gamma:=L\sum_{s=0}^{k-1}q^s =L\frac{q^k-1}{q-1}.$

To bound $\Pr[\mathcal{B}(\mathcal{V}_{[L+1]})]$, it suffices to bound the number of common zeros of the polynomials $P_J$. For $h\ge1$, after deleting coordinate $j$ from a common zero, the remaining coordinates still satisfy $P_J=0$ for every $J$ not containing $j$. We first prove the following lemma and then apply it by induction on $h$.

For a field $K$, a set $S\subseteq K^n$ and $j\in[n]$, write $\pi_{-j}(S)=\{\mathbf{a}_{[n]\setminus\{j\}}:\mathbf{a}\in S\}\subseteq K^{n-1}$.

\begin{lemma}[A projection form of the Schwartz-Zippel lemma]
\label{lem:projection-sz}
Let $K$ be a field and let $S\subseteq K^n$ be a finite set, where $n\ge1$. If $P\in K[Z_1,\ldots,Z_n]$ is a nonzero polynomial that vanishes on $S$, then $|S|\le(\deg P)\max_{j\in[n]}|\pi_{-j}(S)|.$
\end{lemma}

\begin{proof}
Let $P_n=P$. For $j=n,\ldots,1$, write $P_j\in K[Z_1,\ldots,Z_j]$ as a polynomial in $Z_j$. Let $d_j$ be its degree in $Z_j$ and let $P_{j-1}$ be the coefficient of $Z_j^{d_j}$. Then $P_{j-1}$ is a nonzero polynomial in $Z_1,\ldots,Z_{j-1}$. In particular, $P_0$ is the leading coefficient of $P_1(Z_1)$ and hence is a nonzero constant. Since $\deg P_j\ge d_j+\deg P_{j-1}$ for all $j\in[n]$, we have $\sum_{j=1}^n d_j\le\deg P.$

For each $\mathbf{a}=(a_1,\ldots,a_n)\in S$, let $j\in[n]$ be the smallest index with $P_j(a_1,\ldots,a_j)=0$. Such an index exists since $P_0\ne0$ and $P_n(\mathbf{a})=0$. Let $S_j$ be the set of all vectors in $S$ with this index $j$.

For $\mathbf{a}\in S_j$, the leading coefficient $P_{j-1}(a_1,\ldots,a_{j-1})$ is nonzero by the choice of $j$. Thus $P_j(a_1,\ldots,a_{j-1},Z_j)$ has degree $d_j$ in $Z_j$. For any fixed values of the coordinates other than $a_j$, there are at most $d_j$ choices of $a_j$ such that $\mathbf{a}\in S_j$. Therefore, $|S_j|\le d_j|\pi_{-j}(S_j)| \le d_j|\pi_{-j}(S)|.$ Since the sets $S_j$ are pairwise disjoint and have union $S$, we have
\[
    |S|=\sum_{j=1}^n|S_j| \le\sum_{j=1}^n d_j|\pi_{-j}(S)| \le(\deg P)\max_{j\in[n]}|\pi_{-j}(S)|. \qedhere
\]
\end{proof}

\begin{lemma}\label{lem:projection-power}
Let $K$ be a finite field of size $Q$ and let $n,h$ be integers with $0\le h<n$. For each $J\subseteq[n]$ of size $n-h$, let $P_J\in K[Z_j:j\in J]$ be a nonzero polynomial of total degree at most $\Gamma$. Let $\mathbf{\boldsymbol{\alpha}}=(\alpha_1,\ldots,\alpha_n)$, where $\alpha_1,\ldots,\alpha_n$ are chosen independently and uniformly at random from $K$. Then
\[
    \Pr\bigl[P_J(\mathbf{\boldsymbol{\alpha}}_J)=0
    \text{ for all } J\subseteq[n]\text{ with }|J|=n-h\bigr]
    \le (\Gamma/Q)^{h+1}.
\]
\end{lemma}

\begin{proof}
Let $S=\{\mathbf{a}\in K^n:P_J(\mathbf{a}_J)=0 \text{ for all }J\subseteq[n]\text{ with }|J|=n-h\}.$ We prove that $|S|\le\Gamma^{h+1}Q^{n-h-1}$ by induction on $h$ for all $n>h$.

For $h=0$, there is only one polynomial $P_{[n]}$. By Lemma~\ref{lem:projection-sz}, we have $|S|\le\Gamma\max_{j\in[n]}|\pi_{-j}(S)|\le\Gamma Q^{n-1}.$

Now assume $h\ge1$. Applying Lemma~\ref{lem:projection-sz} to any one of the polynomials $P_J$, viewed as a polynomial in $Z_1,\ldots,Z_n$, we have $|S|\le\Gamma\max_{j\in[n]}|\pi_{-j}(S)|.$ Fix any $j\in[n]$. For every $J\subseteq[n]\setminus\{j\}$ of size $n-h$, the polynomial $P_J$ does not contain the variable $Z_j$ and hence vanishes on $\pi_{-j}(S)$. Identify $[n]\setminus\{j\}$ with $[n-1]$ in increasing order. Since $(n-1)-(h-1)=n-h$, by the induction hypothesis for $n-1$ and $h-1$, we have $|\pi_{-j}(S)|\le\Gamma^h Q^{n-h-1}.$ It follows that $|S|\le\Gamma^{h+1}Q^{n-h-1}$. Since $\mathbf{\boldsymbol{\alpha}}$ is uniformly distributed over $K^n$, the desired probability is $\frac{|S|}{Q^n}\le \left(\frac{\Gamma}{Q}\right)^{h+1}.$
\end{proof}

We are now ready to prove our main result.

\begin{thm}\label{thm:random-gab}
Let $q$ be a prime power and let $n,k,m,L$ be positive integers with $1\le k<n$ and $L\ge2$. Let $R=k/n$, $0<\eta<1-R$, and put $A=D_{L+1}=L\lceil\log_q(L+1)\rceil,\,\Gamma=L\frac{q^k-1}{q-1}.$ Suppose that $\eta n\ge 2A$ and
\[
    m\ge\max\left\{n+1,\,
    \left\lceil\log_q\Gamma+
    \frac{4(L+1)n}{\eta}\right\rceil\right\}.
\]
Let $\mathbf{\boldsymbol{\alpha}}=(\alpha_1,\ldots,\alpha_n)$ be uniformly distributed over the set of all vectors in $\F_{q^m}^n$ whose coordinates are linearly independent over $\F_q$. Then with probability at least $1-2q^{-(L+1)n^2}$, the Gabidulin code $\mathcal{G}_{n,k}(\mathbf{\boldsymbol{\alpha}})$ is $\bigl(\frac{L}{L+1}(1-R-\eta),L\bigr)$ average radius list decodable in the rank metric.
\end{thm}

\begin{proof}
Choose $\alpha_1,\ldots,\alpha_n$ independently and uniformly at random from $\F_{q^m}$. Fix a tuple $\mathcal{V}_{[L+1]}$ satisfying~\eqref{eq:random-dimension}. By \eqref{eq:all-minors-vanish}, Lemma~\ref{lem:projection-power} gives $\Pr[\mathcal{B}(\mathcal{V}_{[L+1]})]\le\left(\frac{\Gamma}{q^m}\right)^{h+1}.$

Since every subspace of $\F_q^n$ is the column space of some $n\times n$ matrix over $\F_q$, the number of subspaces of $\F_q^n$ is at most $q^{n^2}$. Thus the number of $(L+1)$-tuples $\mathcal{V}_{[L+1]}$ is at most $q^{(L+1)n^2}$. By the union bound, the probability that $\mathcal{B}(\mathcal{V}_{[L+1]})$ occurs for some tuple satisfying~\eqref{eq:random-dimension} is at most
\[
    q^{(L+1)n^2}\left(\frac{\Gamma}{q^m}\right)^{h+1} =q^{(L+1)n^2-(h+1)(m-\log_q\Gamma)}.
\]
Recall that $h=\lfloor\eta n-A\rfloor$. Since $\eta n\ge2A$, we have $h+1>\eta n-A\ge\eta n/2$. By the assumption on $m$, we have $m-\log_q\Gamma\ge4(L+1)n/\eta$. Hence $(h+1)(m-\log_q\Gamma) \ge2(L+1)n^2.$ Therefore, the above probability is at most $q^{-(L+1)n^2}$.

Let $\mathcal{A}$ be the event that $\alpha_1,\ldots,\alpha_n$ are linearly independent over $\F_q$. For each $j\in[n]$, the probability that $\alpha_j$ belongs to the $\F_q$-linear span of $\alpha_1,\ldots,\alpha_{j-1}$ is at most $q^{j-1-m}$. By the union bound,
\[
    \Pr[\mathcal{A}]\ge1-\sum_{j=1}^n q^{j-1-m}
    =1-\frac{q^n-1}{q^m(q-1)}
    \ge\frac12,
\]
where the last inequality follows from $m\ge n+1$ and $q\ge2$.

Conditioned on $\mathcal{A}$, the distribution of $\mathbf{\boldsymbol{\alpha}}$ is exactly the distribution in the theorem. By Lemma~\ref{lem:bad-list}, if this code is not $\bigl(\frac{L}{L+1}(1-R-\eta),L\bigr)$ average radius list decodable, then $\mathcal{B}(\mathcal{V}_{[L+1]})$ occurs for some tuple satisfying~\eqref{eq:random-dimension}. Conditioned on $\mathcal{A}$, the probability of this event is at most $ \frac{q^{-(L+1)n^2}}{\Pr[\mathcal{A}]} \le2q^{-(L+1)n^2}.$
\end{proof}

\begin{cor}\label{cor:capacity}
Let $q$ be a prime power and let $1\le k<n$. Let $R=k/n$ and $0<\varepsilon<1-R$. Set $L=\lceil 2(1-R)/\varepsilon\rceil$ and suppose that $n\ge 4L\lceil\log_q(L+1)\rceil/\varepsilon$. Then there exists $m=O(n/\varepsilon^2)$ such that, with probability at least $1-2q^{-(L+1)n^2}$, a random Gabidulin code of rate $R$ and block length $n$ over $\F_{q^m}$ is $(1-R-\varepsilon,L)$ average radius list decodable in the rank metric, where $L=O(1/\varepsilon)$.
\end{cor}

\begin{proof}
Let $\eta=\varepsilon/2$. By the assumption on $n$, we have $\eta n\ge 2A$. Since $L\ge 2(1-R)/\varepsilon$, we have
\[
    \frac{L}{L+1}(1-R-\eta)
    =1-R-\eta-\frac{1-R-\eta}{L+1}
    \ge 1-R-\varepsilon.
\]
Moreover, since $\log_q\Gamma\le k+\log_q L$ and $L=O(1/\varepsilon)$, we may take
\[
    m=\max\left\{n+1,
    \left\lceil\log_q\Gamma+
    \frac{8(L+1)n}{\varepsilon}\right\rceil\right\}
    =O(n/\varepsilon^2).
\]
The conclusion follows from Theorem~\ref{thm:random-gab}.
\end{proof}
\section{Proof of Lemma~\ref{lem:symbolic-list}}\label{sec:symbolic-proof}

Recall that $D_t=(t-1)\lceil\log_q t\rceil$ for every integer $t\ge2$. Put $A=D_{L+1}$. Suppose to the contrary that there exist $L+1$ distinct codewords $\mathbf{c}_1,\ldots,\mathbf{c}_{L+1}$ and a vector $\mathbf{y}\in K^N$ such that $\sum_{i=1}^{L+1}d_R(\mathbf{y},\mathbf{c}_i) \le L(N-k-A).$ For $i\in[L+1]$, let $f_i$ be the message polynomial of $\mathbf{c}_i$. Then $f_i$ has $q$-degree at most $k-1$ and $\mathbf{c}_i=(f_i(Z_1),\ldots,f_i(Z_N))$. Let $V_i=\ker_{\F_q}(\mathbf{y}-\mathbf{c}_i)$. By Lemma~\ref{lem:rank-nullity}, we have $\dim(\mathcal{V}_{[L+1]})\ge\sum_{i=1}^{L+1}\dim V_i-N \ge L(k+A).$ Applying Lemma~\ref{lem:minimal-family} with $u=k+A$ and permuting the codewords if necessary, we obtain a subfamily $V_1,\ldots,V_t$, where $2\le t\le L+1$.

Put $\kappa=k+D_t$. Let $S=\sum_{i=1}^t V_i$, let $N'=\dim S$, and let $B\in\F_q^{N\times N'}$ have columns forming a basis of $S$. Put $\mathbf{\boldsymbol{\beta}}=(\beta_1,\ldots,\beta_{N'})=\mathbf{Z}B$. Note that $G_k(\mathbf{Z})B=G_k(\mathbf{\boldsymbol{\beta}})$ and that $\beta_1,\ldots,\beta_{N'}$ are algebraically independent over $\F_q$, since $B$ can be extended to an invertible matrix over $\F_q$.

By identifying $S$ with $\F_q^{N'}$ using the columns of $B$ as a basis, we may assume that $\sum_{i=1}^t V_i=\F_q^{N'}$. All dimensions of these subspaces and their sums remain unchanged. By replacing $\mathbf{y}$ with $(\mathbf{y}-\mathbf{c}_1)B$ and $f_i$ with $f_i-f_1$, we may assume that $f_1=0$ and $ \bigl(\mathbf{y}- (f_i(\beta_1),\ldots,f_i(\beta_{N'}))\bigr) \mathbf{v}=0$ for every column vector $\mathbf{v}\in V_i$ and $i\in[t]$.

We will show that $\ker R_{G_\kappa(\mathbf{\boldsymbol{\beta}}),\mathcal{V}_{[t]}}$ has dimension at most $D_t$ and then construct $D_t+1$ linearly independent vectors in this kernel. Let $d=N'-\kappa$. Since $D_t\le A$ and $\dim V_i\ge k+A$, we have $N'\ge k+A\ge\kappa$. If $N'=\kappa$, then $V_i=\F_q^{N'}$ for all $i\in[t]$. Thus all $f_i$ have the same evaluations at $\beta_1,\ldots,\beta_{N'}$, contradicting their distinctness by Corollary~\ref{cor:moore-rank}. Hence $d\ge1$.

Let $U_i=V_i^\perp$ for $i\in[t]$, where orthogonal complements are taken in $\F_q^{N'}$ with respect to the usual dot product. Then $\dim U_i=N'-\dim V_i\le d$. For any partition $P_1\sqcup\cdots\sqcup P_s=[t]$, Lemmas~\ref{lem:orthogonal-complements} and~\ref{lem:minimal-family} give
\[
\begin{aligned}
    \sum_{j=1}^s\dim\left(\bigcap_{i\in P_j}U_i\right)
    =sN'-\sum_{j=1}^s
    \dim\left(\sum_{i\in P_j}V_i\right)\le(s-1)(N'-k-A)\le(s-1)d.
\end{aligned}
\]

For the next lemma and propositions, let $N'$ be any positive integer. Let $Y_1,\ldots,Y_{N'}$ be algebraically independent over $\F_q$ and put $\mathbf{Y}=(Y_1,\ldots,Y_{N'})$. Let $F=\F_q(Y_1,\ldots,Y_{N'})$ and $E=\spa_{\F_q}\{Y_1,\ldots,Y_{N'}\}.$ For any $\F_q$-subspace $W$ of $E$, let $p_W(X)=\prod_{w\in W}(X-w)$. By Lemma~\ref{lem:linearized-poly}, $p_W(X)$ is monic and $q$-linearized of $q$-degree $\dim W$.

The following lemma is a variant of \cite[Theorem~4.7]{GXYZ24} (Theorem~1.2 in the erratum). While the corrected theorem assumes $q\ge b-1$ to show that the coefficient matrix has full rank, we give a lower bound on its rank for any prime power $q$. Our proof follows Case~2 of the corrected proof, but we choose the hyperplane in a different way.

\begin{lemma}\label{lem:key-deficit}
Let $1\le d\le N'$ and $b\ge1$ be integers, and let $r_1,\ldots,r_b$ be positive integers with $\sum_{i=1}^b r_i=d$. Suppose that $W_1,\ldots,W_b$ are $\F_q$-subspaces of $E$ such that
\begin{equation}\label{eq:key-admissible}
    \dim W_i=d-r_i,\qquad
    \dim\left(\bigcap_{i\in I}W_i\right)
    \le d-\sum_{i\in I}r_i
\end{equation}
for all $i\in[b]$ and any set $\emptyset\ne I\subseteq[b]$. Let $M$ be the $d\times d$ matrix whose $i$th block consists of the coefficient vectors of $p_{W_i}(X),p_{W_i}(X)^q,\ldots,p_{W_i}(X)^{q^{r_i-1}}$, where the columns correspond to $X,X^q,\ldots,X^{q^{d-1}}$. Then $\rank_F M\ge d-(b-1)\lceil\log_q b\rceil.$
\end{lemma}

\begin{proof}
We prove the lemma by induction on $d$ for all $N'\ge d$. If $b=1$, then $r_1=d$ and $W_1=\{0\}$. In this case, $M$ is the identity matrix.

Now suppose that $b\ge2$. Put $a=\lceil\log_q b\rceil$. After permuting the pairs $(W_i,r_i)$, we may assume that $r_b=\max_{i\in[b]}r_i$. The last $r_b$ rows of $M$ are linearly independent, since the corresponding polynomials have distinct $q$-degrees $d-r_b,\ldots,d-1$. If $r_b\le a$, then $d-\rank_F M\le d-r_b =\sum_{i=1}^{b-1}r_i\le(b-1)a,$ as desired.

Now assume that $r_b>a$. We first show that there exists a hyperplane $\mathcal{H}$ of $E$ containing $W_b$ such that, after replacing each $W_i$ by $W_i\cap \mathcal{H}$ and decreasing both $d$ and $r_b$ by one, the conditions in \eqref{eq:key-admissible} still hold.

For any nonempty set $I\subseteq[b]$, let $W(I)=\bigcap_{i\in I}W_i$ and $r(I)=\sum_{i\in I}r_i$. We say that $I$ is tight if $\dim W(I)=d-r(I)$. Suppose that $I$ and $J$ are tight and $I\cap J\ne\emptyset$. Since $W(I)+W(J)\subseteq W(I\cap J)$ and $W(I)\cap W(J)=W(I\cup J)$, we have
\[
\begin{aligned}
    2d-r(I)-r(J)
    &=\dim W(I)+\dim W(J)\le\dim W(I\cap J)+\dim W(I\cup J)\\
    &\le 2d-r(I\cap J)-r(I\cup J)=2d-r(I)-r(J).
\end{aligned}
\]
Thus all the inequalities above hold with equality. In particular, $I\cup J$ is also tight.

The tight subsets of $[b-1]$ that are maximal under inclusion form a partition of $[b-1]$, since every singleton is tight. Hence there are at most $b-1$ such sets. For each maximal tight subset $\Omega$ of $[b-1]$, we have
\[
    \dim((W(\Omega)+W_b)/W_b)
    =\dim W(\Omega)-\dim W(\Omega\cup\{b\})
    \ge (d-r(\Omega))-(d-r(\Omega)-r_b)=r_b.
\]

Choose an $\F_q$-linear functional $\varphi$ on $E/W_b$ uniformly at random. For each maximal tight subset $\Omega$ of $[b-1]$, the probability that $\varphi$ vanishes on $(W(\Omega)+W_b)/W_b$ is $q^{-\dim((W(\Omega)+W_b)/W_b)}\le q^{-r_b}$. By the union bound, the probability that $\varphi$ vanishes on at least one of these subspaces is at most $(b-1)q^{-r_b}<1.$ Thus we can choose a linear functional $\varphi$ which does not vanish on any of these subspaces. In particular, $\varphi\ne0$. Let $\mathcal{H}$ be the preimage of $\ker\varphi$ under the quotient map from $E$ to $E/W_b$. Then $\mathcal{H}$ is a hyperplane of $E$ such that $W_b\subseteq \mathcal{H}$ and $W(\Omega)\not\subseteq \mathcal{H}$ for every maximal tight subset $\Omega$ of $[b-1]$.

Put $W'_i=W_i\cap \mathcal{H}$ for all $i\in[b]$, $d'=d-1$, $r'_i=r_i$ for $i<b$, and $r'_b=r_b-1$. We now verify \eqref{eq:key-admissible} for the subspaces $W'_i$ and the integers $r'_i$. For any nonempty set $I\subseteq[b]$, we have $\bigcap_{i\in I}W'_i=W(I)\cap \mathcal{H}$. If $b\in I$, then $\dim(W(I)\cap \mathcal{H})=\dim W(I) \le d-r(I)=d'-\sum_{i\in I}r'_i.$ If $b\notin I$ and $I$ is not tight, then $ \dim(W(I)\cap \mathcal{H})\le\dim W(I) \le d-r(I)-1=d'-\sum_{i\in I}r'_i.$ Finally, if $b\notin I$ and $I$ is tight, then $I\subseteq\Omega$ for some maximal tight subset $\Omega$ of $[b-1]$. Since $W(\Omega)\subseteq W(I)$ and $W(\Omega)\not\subseteq \mathcal{H}$, we have $W(I)\not\subseteq \mathcal{H}$. Thus, $\dim(W(I)\cap \mathcal{H})=\dim W(I)-1 =d'-\sum_{i\in I}r'_i.$ In particular, since every singleton is tight, we have $\dim W'_i=d'-r'_i$ for all $i\in[b]$. Moreover, $r'_b\ge1$ and $\sum_{i=1}^b r'_i=d'$. Hence the new subspaces and integers satisfy all the conditions in the lemma.

Choose a basis $Y'_1,\ldots,Y'_{N'-1}$ of $\mathcal{H}$ and extend it by $T$ to a basis of $E$. These basis elements are algebraically independent over $\F_q$, since the change of basis is invertible over $\F_q$. Let $F_{\mathcal{H}}=\F_q(Y'_1,\ldots,Y'_{N'-1})$. Then $F=F_{\mathcal{H}}(T)$. For each $i<b$, since $W_i\not\subseteq \mathcal{H}$, we may write $W_i=W'_i\oplus\langle T+v_i\rangle_{\F_q}$ for some $v_i\in \mathcal{H}$.

Let $h_i(X)=p_{W'_i}(X)$ for $i\in[b]$. By Corollary~\ref{lem:subspace-poly}, for each $i<b$, we have $p_{W_i}(X) =h_i(X)^q-h_i(T+v_i)^{q-1}h_i(X).$ Note that $h_i(T+v_i)$ is a monic polynomial in $T$ of degree $q^{\dim W'_i}$. Therefore, viewing $p_{W_i}(X)$ as a polynomial in $T$, its leading coefficient is $-h_i(X)$. It follows that for $0\le j<r_i$, the leading coefficient of $p_{W_i}(X)^{q^j}$ with respect to $T$ is $-h_i(X)^{q^j}$. For $i=b$, since $W'_b=W_b\subseteq \mathcal{H}$, the polynomials $p_{W_b}(X)^{q^j}$ do not depend on $T$.

Let $M'$ be the $(d-1)\times(d-1)$ matrix corresponding to the subspaces $W'_i$ and the integers $r'_i$. By the induction hypothesis, $\rank_{F_{\mathcal{H}}}M'\ge d-1-(b-1)a.$ We now show that $\rank_F M\ge\rank_{F_{\mathcal{H}}}M'+1$.

For each row of $M$, take the coefficient vector of the highest power of $T$ occurring in that row. For $i<b$, the resulting rows are the negatives of the corresponding rows of $M'$ with a zero appended. The first $r_b-1$ rows of the last block are also the corresponding rows of $M'$ with a zero appended. The last row of $M$ has last entry one, since $p_{W_b}(X)^{q^{r_b-1}}$ is monic of $q$-degree $d-1$.

Thus the resulting matrix has the form
\[
    \begin{pmatrix}
        \Lambda M'&\mathbf{0}\\
        *&1
    \end{pmatrix},
\]
where $\Lambda$ is a diagonal matrix whose diagonal entries are either $1$ or $-1$. Let $v=\rank_{F_{\mathcal{H}}}M'+1$ and choose a nonzero minor of order $v$ of this matrix. Let $e_1,\ldots,e_v$ be the degrees in $T$ of the corresponding rows of $M$. By multilinearity of the determinant, the coefficient of $T^{e_1+\cdots+e_v}$ in the corresponding minor of $M$ is exactly the chosen nonzero minor. Hence this minor of $M$ is nonzero, and
\[
    \rank_F M \ge\rank_{F_{\mathcal{H}}}M'+1 \ge d-1-(b-1)a+1 =d-(b-1)a. \qedhere
\]
\end{proof}

The following proposition is a variant of \cite[Theorem~16]{GXYZ25}. Under the partition condition below, instead of showing that the intersection is zero, we show that its dimension is at most $D_t$ for any prime power $q$.

\begin{prop}\label{prop:key-images}
Let $1\le d\le N'$ and $t\ge2$, and put $H=G_d(\mathbf{Y})$. Let $U_1,\ldots,U_t\subseteq\F_q^{N'}$ be subspaces of dimension at most $d$. Suppose that for any partition $P_1\sqcup\cdots\sqcup P_s=[t]$, we have $\sum_{j=1}^s\dim\left(\bigcap_{i\in P_j}U_i\right) \le(s-1)d.$ Then $ \dim_F\left(\bigcap_{i=1}^t H_{U_i}\right)\le D_t.$
\end{prop}

\begin{proof}
By Lemmas~\ref{lem:partition-allocation} and~\ref{lem:space-extension}, there exist nonnegative integers $r_1,\ldots,r_t$ with $\sum_{i=1}^t r_i=d$ and subspaces $\widehat U_i\supseteq U_i$, $i\in[t]$, such that $\dim\widehat U_i=d-r_i$ and $ \dim\left(\bigcap_{i\in I}\widehat U_i\right) \le d-\sum_{i\in I}r_i$ for any set $\emptyset\ne I\subseteq[t]$.

After permuting the subspaces and the corresponding integers $r_i$, we may assume that $r_i>0$ for $i\in[b]$ and $r_i=0$ for $b<i\le t$, where $1\le b\le t$. Note that $\sum_{i=1}^b r_i=d$. For each $i\in[b]$, let $W_i=\{\mathbf{Y}\mathbf{u}: \mathbf{u}\in\widehat U_i\}\subseteq E$, with $\mathbf{u}$ viewed as a column vector. Since the map sending $\mathbf{u}$ to $\mathbf{Y}\mathbf{u}$ is an $\F_q$-linear isomorphism from $\F_q^{N'}$ to $E$, we have $\dim W_i=d-r_i$ and $\dim\left(\bigcap_{i\in I}W_i\right) \le d-\sum_{i\in I}r_i$ for any set $\emptyset\ne I\subseteq[b]$. Let $M$ be the coefficient matrix defined in Lemma~\ref{lem:key-deficit}. By this lemma, $\rank_F M\ge d-(b-1)\lceil\log_q b\rceil \ge d-D_t.$

Consider any $i\in[b]$ and $0\le j<r_i$. Let $\mathbf{w}$ be the coefficient row of $p_{W_i}(X)^{q^j}$ in $M$. For any $\mathbf{u}\in U_i$, since the entries of $\mathbf{u}$ are in $\F_q$, we have $\mathbf{w}H\mathbf{u}  =p_{W_i}(\mathbf{Y}\mathbf{u})^{q^j}=0,$ where the last equality holds since $\mathbf{Y}\mathbf{u}\in W_i$. Thus $\mathbf{w}\mathbf{z}=0$ for any column vector $\mathbf{z}\in H_{U_i}$.

It follows that every row of $M$ vanishes on $\bigcap_{i=1}^t H_{U_i}$. Therefore,
\[
    \dim_F\left(\bigcap_{i=1}^t H_{U_i}\right)
    \le\dim_F\ker M
    =d-\rank_F M
    \le D_t.
    \qedhere
\]
\end{proof}

The next lemma relates the kernels of $R_{G_\kappa,\mathcal{V}_{[t]}}$ and $M_{H,\mathcal{U}_{[t]}}$.
\nopagebreak[4]

\begin{lemma}[{\cite[Theorem~19]{GXYZ25}}]
\label{lem:parity-check-connection}
Let $G_\kappa$ and $H$ be the generator and parity check matrices of an $[N',\kappa]_K$ Gabidulin code. Let $t\ge2$, and let $U_1,\ldots,U_t\subseteq\F_q^{N'}$ be subspaces. Put $V_i=U_i^\perp$ for $i\in[t]$. Then
\[
    \dim_K\ker R_{G_\kappa,\mathcal{V}_{[t]}}
    \le\dim_K\ker M_{H,\mathcal{U}_{[t]}}.
\]
\end{lemma}

The following proposition is a variant of~\cite[Theorem~20]{GXYZ25}. After expressing the center in the coordinates of $\sum_{i=1}^t V_i$, we bound the kernel dimension by $D_t$.

\begin{prop}\label{prop:key-kernel}
Let $U_1,\ldots,U_t$ satisfy the conditions in Proposition~\ref{prop:key-images}, where $1\le d<N'$. Let $V_i=U_i^\perp$ for $i\in[t]$ and put $\kappa=N'-d$. Let $\mathbf{\boldsymbol{\beta}}=(\beta_1,\ldots,\beta_{N'})\in K^{N'}$, where $\beta_1,\ldots,\beta_{N'}$ are algebraically independent over $\F_q$. Then $\dim_K\ker R_{G_\kappa(\mathbf{\boldsymbol{\beta}}), \mathcal{V}_{[t]}}\le D_t.$
\end{prop}

\begin{proof}
Put $H=G_d(\mathbf{Y})$. For each $i\in[t]$, choose $B_i\in\F_q^{N'\times\dim U_i}$ whose columns form a basis of $U_i$. Since $\dim U_i\le d$ and the entries of $\mathbf{Y}B_i$ are linearly independent over $\F_q$, Corollary~\ref{cor:moore-rank} gives $ \dim_F H_{U_i} =\rank_F(HB_i)=\dim U_i.$ By Lemma~\ref{lem:intersection-rank} and Proposition~\ref{prop:key-images}, we have
\[
\begin{aligned}
    \dim_F\ker M_{H,\mathcal{U}_{[t]}}
    =\sum_{i=1}^t\dim U_i
    -\rank_F M_{H,\mathcal{U}_{[t]}}=\dim_F\left(\bigcap_{i=1}^t
    H_{U_i}\right)
    \le D_t.
\end{aligned}
\]

Let $P(\mathbf{Y})$ be a nonzero minor of largest order of $M_{H,\mathcal{U}_{[t]}}$, where we take $P=1$ if the matrix has rank zero. By Lemma~\ref{lem:moore}, $P(\mathbf{Y})\det G_{N'}(\mathbf{Y})$ is a nonzero polynomial. Let $E_0$ be a finite extension field of $\F_q$ with $|E_0|>\deg(P(\mathbf{Y})\det G_{N'}(\mathbf{Y}))$. By Lemma~\ref{lem:projection-sz}, this polynomial cannot vanish on all of $E_0^{N'}$. Thus there exists $\mathbf{\boldsymbol{\zeta}}\in E_0^{N'}$ such that $P(\mathbf{\boldsymbol{\zeta}})  \det G_{N'}(\mathbf{\boldsymbol{\zeta}})\ne0.$ Let $H_0=G_d(\mathbf{\boldsymbol{\zeta}})$. Since $P(\mathbf{\boldsymbol{\zeta}})\ne0$, we have
\[
    \dim_{E_0}\ker M_{H_0,\mathcal{U}_{[t]}}
    \le\dim_F\ker M_{H,\mathcal{U}_{[t]}}
    \le D_t.
\]

Since the entries of $\mathbf{\boldsymbol{\zeta}}$ are linearly independent over $\F_q$, by Lemma~\ref{lem:gab-duality}, there exists $\mathbf{\boldsymbol{\xi}}=(\xi_1,\ldots,\xi_{N'})\in E_0^{N'}$ such that $G_\kappa(\mathbf{\boldsymbol{\xi}})$ and $H_0$ are the generator and parity check matrices of an $[N',\kappa]_{E_0}$ Gabidulin code, respectively. By Lemma~\ref{lem:parity-check-connection}, we have
\[
    \dim_{E_0}\ker
    R_{G_\kappa(\mathbf{\boldsymbol{\xi}}),\mathcal{V}_{[t]}}
    \le\dim_{E_0}\ker M_{H_0,\mathcal{U}_{[t]}}
    \le D_t.
\]

Fix the same bases of the $V_i$ for these matrices. Assigning values to $Y_1,\ldots,Y_{N'}$ does not increase the rank of $R_{G_\kappa(\mathbf{Y}),\mathcal{V}_{[t]}}$, since if a minor is nonzero after the assignment, then it must have been nonzero before the assignment. Since $\beta_1,\ldots,\beta_{N'}$ are algebraically independent over $\F_q$, we have
\[
    \dim_K\ker
    R_{G_\kappa(\mathbf{\boldsymbol{\beta}}),\mathcal{V}_{[t]}}
    =\dim_F\ker R_{G_\kappa(\mathbf{Y}),\mathcal{V}_{[t]}}\le\dim_{E_0}\ker
    R_{G_\kappa(\mathbf{\boldsymbol{\xi}}),\mathcal{V}_{[t]}}
    \le D_t.  \qedhere
\]
\end{proof}

We now return to the subspaces $V_1,\ldots,V_t$, the vector $\mathbf{\boldsymbol{\beta}}$, and the parameters fixed at the beginning of this section, where $\kappa=k+D_t$. By Proposition~\ref{prop:key-kernel}, the dimension of $\ker R_{G_\kappa(\mathbf{\boldsymbol{\beta}}),\mathcal{V}_{[t]}}$ over $K$ is at most $D_t$. We will show that this kernel contains $D_t+1$ linearly independent vectors, a contradiction.

For each $i\in[t]$ and $0\le j\le D_t$, the polynomial $f_i(X)^{q^j}$ is $q$-linearized of $q$-degree at most $k-1+j\le\kappa-1$. Let $\mathbf{x}_i^{(j)}\in K^\kappa$ be its coefficient vector with respect to $X,X^q,\ldots,X^{q^{\kappa-1}}$. Then $\mathbf{x}_i^{(j)} G_\kappa(\mathbf{\boldsymbol{\beta}})  =(f_i(\beta_1)^{q^j},\ldots, f_i(\beta_{N'})^{q^j}).$ For $0\le j\le D_t$, put $\mathbf{u}_j=(\mathbf{y}^{q^j}, \mathbf{x}_2^{(j)},\ldots,\mathbf{x}_t^{(j)}),$ where $\mathbf{y}^{q^j}=(y_1^{q^j},\ldots,y_{N'}^{q^j})$.

For any column vector $\mathbf{v}\in V_i$, since the entries of $\mathbf{v}$ are in $\F_q$, we have
\[
    (\mathbf{y}^{q^j}-\mathbf{x}_i^{(j)}
    G_\kappa(\mathbf{\boldsymbol{\beta}}))\mathbf{v}=
    \left(\sum_{a=1}^{N'}v_a
    (y_a-f_i(\beta_a))\right)^{q^j}=0.
\]
Since $f_1=0$, we have $\mathbf{x}_1^{(j)}=\mathbf{0}$. It follows that $\mathbf{u}_j\in\ker R_{G_\kappa(\mathbf{\boldsymbol{\beta}}),\mathcal{V}_{[t]}}$ for all $0\le j\le D_t$.

Since $f_1=0$ and $f_2\ne f_1$, we have $f_2\ne0$. The polynomials $f_2(X)^{q^j}$, $0\le j\le D_t$, have distinct $q$-degrees. Their coefficient vectors $\mathbf{x}_2^{(j)}$, $0\le j\le D_t$, are therefore linearly independent over $K$. It follows that $\mathbf{u}_0,\ldots,\mathbf{u}_{D_t}$ are linearly independent over $K$, contradicting Proposition~\ref{prop:key-kernel}. This completes the proof of Lemma~\ref{lem:symbolic-list}.

Combining Lemma~\ref{lem:symbolic-list} with the results of the previous section completes the proofs of Theorem~\ref{thm:random-gab} and Corollary~\ref{cor:capacity}.

\paragraph{AI Acknowledgment.}
The author first observed that, by aiming for the average radius bound $\frac{L}{L+1}(n-k-A)$ instead of the exact generalized Singleton bound, one can allow a small loss in the rank of the coefficient matrix. This makes it possible to consider different cases according to the value of $r_b$ in the proof of the corrected version of \cite[Theorem~4.7]{GXYZ24} and overcome the restriction on $q$. This is the main idea behind Lemma~\ref{lem:key-deficit}.

The remaining proofs in this paper were developed with the assistance of GPT-6. In particular, GPT-6 observed that, instead of proving that the reduced matrix has full column rank, it suffices to show that its kernel is contained in a subspace in which a fixed pair of messages are equal. This observation helped improve the probability analysis for random evaluation points, allowing us to take $m/n=O(1/\varepsilon^2)$. The author takes full responsibility for the content and correctness of this paper.

\bibliographystyle{alpha}
\bibliography{refs}

\end{document}